\documentclass[10pt,onecolumn,superscriptaddress]{revtex4-2}
\usepackage{graphicx}
\usepackage{epstopdf}            
\DeclareGraphicsExtensions{.pdf,.png,.jpg,.eps}
\graphicspath{{./}{figs/}{figures/}}
\usepackage{subfigure}
\usepackage[percent]{overpic}
\usepackage{dcolumn}
\usepackage{bm}
\usepackage{braket}
\usepackage{amsmath,amssymb}
\usepackage{bbm}

\usepackage[dvipsnames]{xcolor}
\usepackage{ulem}

\DeclareMathOperator{\Tr}{Tr}

\makeatletter
\newcommand{\fmarki}{\ensuremath{\dagger}}
\newcommand{\fmarkii}{*}
\newcommand{\fmarkiii}{\ensuremath{\ddagger}}
\newcommand{\fmarkiv}{\ensuremath{\mathsection}}
\newcommand{\fmarkv}{\ensuremath{\mathparagraph}}
\newcommand{\fmarkvi}{\ensuremath{\|}}
\newcommand{\fmarkvii}{**}
\newcommand{\fmarkviii}{\ensuremath{\dagger\dagger}}
\newcommand{\fmarkix}{\ensuremath{\ddagger\ddagger}}
                
\def\@fnsymbol#1{{\ifcase#1\or \fmarki\or \fmarkii\or \fmarkiii\or \fmarkiv\or \fmarkv\or \fmarkvi\or \fmarkvii\or \fmarkviii\or \fmarkix \else\@ctrerr\fi}}
\makeatother

\begin{document}

\title{Heralded Dual-Rail Hybrid DV--CV Entanglement and Teleportation}

\author{Zeeshan Ali Safdar Jadoon}
\affiliation{Center for Quantum Technology, Korea Institute of Science and Technology (KIST), Seoul, 02792, Republic of Korea}

\author{Parvatharajan Dhilipan}
\affiliation{Center for Quantum Technology, Korea Institute of Science and Technology (KIST), Seoul, 02792, Republic of Korea}

\author{Seokjin Kim}
\affiliation{Center for Quantum Technology, Korea Institute of Science and Technology (KIST), Seoul, 02792, Republic of Korea}

\author{Hyang-Tag Lim}
\affiliation{Center for Quantum Technology, Korea Institute of Science and Technology (KIST), Seoul, 02792, Republic of Korea}
\affiliation{Division of Quantum Information, KIST School, Korea University of Science and Technology (UST), Seoul, 02792, Republic of Korea}

\author{Yong-Su Kim}
\email{yong-su.kim@kist.re.kr}
\affiliation{Center for Quantum Technology, Korea Institute of Science and Technology (KIST), Seoul, 02792, Republic of Korea}
\affiliation{Division of Quantum Information, KIST School, Korea University of Science and Technology (UST), Seoul, 02792, Republic of Korea}

\author{Jaehak Lee}
\email{jaehaklee@kist.re.kr}
\affiliation{Center for Quantum Technology, Korea Institute of Science and Technology (KIST), Seoul, 02792, Republic of Korea}
\affiliation{Division of Quantum Information, KIST School, Korea University of Science and Technology (UST), Seoul, 02792, Republic of Korea}


\begin{abstract}
Entanglement between a dual-rail polarization qubit and a cat-state qubit is a key resource for interfacing discrete-variable (DV) and continuous-variable (CV) photonic encodings. A scheme is presented for preparing this resource with an explicit herald from a Bell-state measurement on ancillary modes, in which photon-number-resolving detection rejects multiphoton false heralds while leaving the resource modes unmeasured. The heralded state is derived for finite detector efficiency, showing that its one-photon component closely approaches the target entangled state, whereas the vacuum of the weak coherent seed limits the DV heralding efficiency. The resulting resource is used to analyze teleportation in both directions: DV$\to$CV teleportation achieves high conditional fidelity, and CV$\to$DV teleportation with a parity-resolving Bell measurement recovers the target qubit exactly for odd-parity outcomes, whereas even-parity outcomes distort the relative logical amplitudes at finite cat amplitude.
\end{abstract}

\maketitle


\section{Introduction}

Combining discrete variable (DV) and continuous variable (CV)
photonic encodings brings together complementary resources for
quantum information processing~\cite{Andersen2015NatPhys, Lee2026}. Single
photon qubits support projective measurements and linear optical
logic gates~\cite{Kok2007RMP}, while CV states based on coherent and squeezed light support
deterministic Gaussian operations~\cite{Weedbrook_RMP2012}.
Coherent state superpositions~\cite{Cochrane1999BosonicCode,Lund2008}
and approximate optical Gottesman--Kitaev--Preskill
states~\cite{Konno2024,Larsen2025,Kim2026} provide bosonic resources for
quantum error correction and computation. Hybrid quantum computing architectures
combine photonic DV and CV degrees of freedom in joint logical
encodings~\cite{Lee2013,Omkar2020,Omkar2021,Lee2024}, allowing the efficient implementation of logical operations.
Hybrid entanglement also enables
coherent transfer between distinct encodings, allowing quantum
information to be processed in either representation.

Early demonstrations of optical hybrid entanglement connected
single-rail DV qubits to CV states~\cite{Jeong2014NatPhoton,Morin2014}.
These resources enabled teleportation and encoding
conversion~\cite{Ulanov2017PRL,Darras2023}, as well as entanglement
swapping between different optical resources~\cite{Guccione2020}.
The single-rail DV approach is experimentally convenient because the DV qubit is encoded in a single bosonic mode.
However, photon loss maps the logical state \(\ket{1}\)
onto \(\ket{0}\), causing amplitude damping within the qubit
space, rather than a detectable erasure error. Further, single-qubit gates require non-Gaussian operations.
On the other hand, a dual-rail qubit, or a polarization qubit, instead occupies the one-photon
subspace of two orthogonal modes. Vacuum is outside the logical
space and represents an erasure, so polarization-independent photon loss
preserves the state of a surviving photon. Arbitrary single
qubit rotations can be implemented using only wave plates~\cite{Kok2007RMP}.

These properties motivate the use of the dual-rail encoding for the DV part of the hybrid resource.
Polarization--CV interfaces retain these operational advantages, for example, in bidirectional teleportation under photon loss~\cite{Park2012}.
The preparation of polarization--CV entanglement has developed
through interference and conditional photodetection. Combining a
polarization-entangled photon pair with a coherent state
superposition permits high resource fidelity with inefficient
detectors at the cost of preparation
probability~\cite{Kwon2015,Li2018}. Both schemes account for inefficient on--off detection, and dark counts and approximate
resource states are also considered in Ref.~\cite{Li2018}. Related proposals
employ photon number resolution for polarized coherent state
resources~\cite{Le2021}, or two photon Bell projections for remote
hybrid generation~\cite{Wen2021}.
Experimentally, polarization--cat
entanglement has supported polarization-to-CV
teleportation~\cite{sychev_NatComm2018}; reconstruction of the joint
state has subsequently quantified its entanglement and
coherence~\cite{Xu2025}.

In these experiments, the characterization
of the resource is conditioned on the detection of the DV photon.
Reliable identification of single-photon events via photon-number resolving, while rejecting source vacuum and multiphoton contributions, is therefore essential to the performance of an optical interface.
A closely related benefit of photon-number resolution has been noted in interference between polarization and single-rail qubits~\cite{Drahi2021}, where resolving the photon number enables the suppression of multiphoton contributions.
Related approaches include conditional resource engineering through additional photon subtraction~\cite{Huang2019NJP}, which improves the quality of hybrid resource states, and multiphoton error suppression by combining photon counting with homodyne conditioning in Bell measurements~\cite{Asenbeck2024}.

This work presents a heralded polarization--cat interface in which
an ancillary Bell-state measurement (BSM) suppresses multiphoton
preparation errors. The scheme correlates the idler mode of the DV source with a photon tapped from an even cat state.
Interference of the ancillary modes and photon-number-resolving
detectors (PNRDs) select events with exactly one detected photon across the two outputs, providing a preparation herald while leaving both resource modes unmeasured. With ideal ancillary detection,
emissions containing more than one ancillary photon are rejected.
For balanced source amplitudes, the retained resource component
with one photon in the DV mode corresponds to the intended maximally entangled
state of polarization and orthogonal even and odd cats.
We also derive analytical expressions for finite detector efficiency, identifying
residual preparation errors including coherence between
indistinguishable emission amplitudes.

The resulting resource determines the conditional teleportation
maps in both directions. In DV$\!\to$CV teleportation, resource
filtering followed by a polarization BSM gives near-unit conditional
fidelity and excludes source vacuum contributions without
measuring the CV output. In CV$\!\to$DV teleportation, the parity BSM
is performed on the CV modes, while the polarization output is postselected onto the one-photon subspace. The vacuum remains compatible with the
ancillary herald, limiting the success probability while not affecting the conditional fidelity. Our analysis demonstrates how the ancillary BSM suppresses preparation errors and how its finite efficiency affects the performance of both teleportation protocols.

The remainder of this paper is organized as follows. Section~\ref{sec:resource_prep} formulates the PNRD-based heralded resource model and identifies how detector efficiency determines the composition of the retained ensemble. Sections~\ref{sec:DVtoCV} and \ref{sec:CVtoDV} apply this model to DV $\to$ CV and CV $\to$ DV teleportation, showing that a single detector model description governs both resource preparation and Bell-measurement analysis. Section~\ref{sec:conclusion} summarizes the implications of these results in hybrid quantum communication and computation.

\section{Resource State Preparation}
\label{sec:resource_prep}

The intended resource entangles a single photon polarization qubit
in mode \(A\) with even and odd cat states in mode \(D\):
\begin{equation}
\ket{R}_{AD}
=c_H\ket{H}_A\ket{\mathrm{cat}_{+}}_D
+c_V\ket{V}_A\ket{\mathrm{cat}_{-}}_D,
\qquad |c_H|^2+|c_V|^2=1.
\label{eq:idealR}
\end{equation}
Cat states are defined as
\(\ket{\mathrm{cat}_{\pm}}=N_{\pm}(\ket{\alpha}\pm\ket{-\alpha})\),
where \(N_{\pm}=[2\pm2e^{-2|\alpha|^2}]^{-1/2}\).
The even and odd cat states are exactly orthogonal, although their
coherent components have finite overlap
\(\langle\alpha|-\alpha\rangle=e^{-2|\alpha|^2}\).

\begin{figure}[t]
\centerline{\includegraphics[width=9cm]{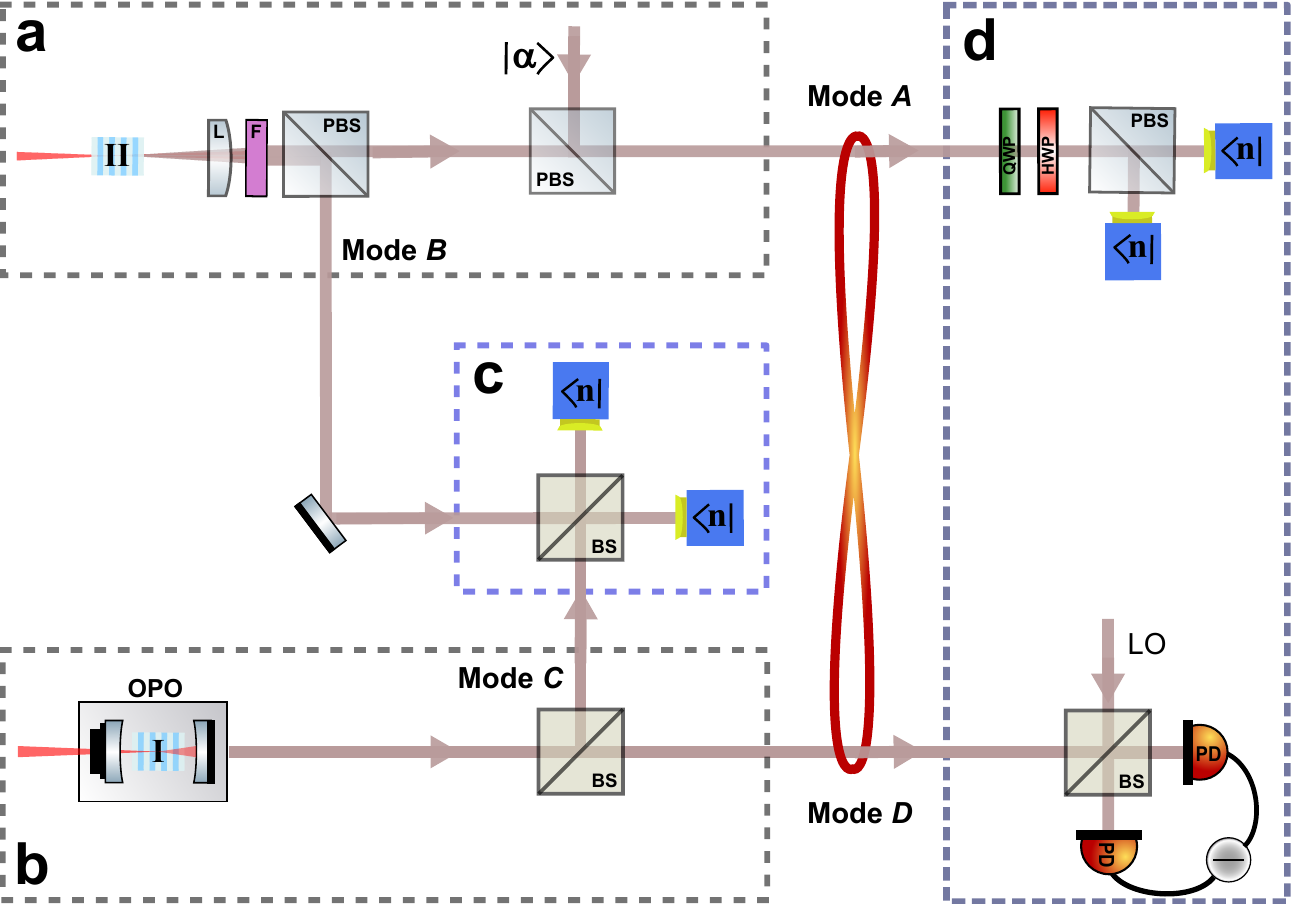}}
\caption{Conceptual scheme of resource preparation and verification.
\textbf{(a)} Preparation of the DV state in Eq.~\eqref{eq:DVstate}.
\textbf{(b)} A weak tap correlates the photon number in \(C\) with
the cat parity in \(D\), as described by Eq.~\eqref{eq:CVstate}.
\textbf{(c)} A Bell measurement on \(B\) and \(C\), conditioned
on exclusive single photon records, heralds the state of \((A,D)\).
Equation~\eqref{eq:idealR} gives its intended one photon contribution;
vacuum in \(A\) limits the DV heralding efficiency.
\textbf{(d)} Polarization analysis in \(A\) and homodyne tomography
in \(D\) characterize the conditional state after the ancillary
herald and photon selection in \(A\).
Component symbols: OPO, optical parametric oscillator; I/II, nonlinear
crystal; L, lens; F, filter; PBS, polarizing beam splitter;
BS, nonpolarizing beam splitter; QWP, quarter wave plate;
HWP, half wave plate; LO, local oscillator;
\(\bra n\), photon number resolving detector; PD, photodetector.}
\label{fig:fig_1}
\end{figure}

Figure~\ref{fig:fig_1} shows the resource preparation and verification
scheme. In Fig.~\ref{fig:fig_1}(a), the DV source correlates the
polarization in mode \(A\) with the ancillary mode \(B\), with
\(\{\ket{H}_A,\ket{V}_A\}\) defining the logical basis of DV.
In Fig.~\ref{fig:fig_1}(b), a weak tapping beam splitter couples
the CV mode \(D\) to an initially empty mode \(C\). The number of tapped photons is correlated with the cat parity in \(D\).
The modes \(B\) and \(C\) then interfere in a balanced beam splitter,
and the output modes \(B'\) and \(C'\) are measured with photon
number resolving detectors (PNRDs) [Fig.~\ref{fig:fig_1}(c)].
An exclusive single photon record provides a heralding signal for
the conditional state of \((A,D)\). Finally, polarization analysis
in \(A\) and homodyne tomography in \(D\) characterize the resource
[Fig.~\ref{fig:fig_1}(d)].

\subsection{Resource State Preparation}
\label{sec:resource_prep_PNRD}

\subsubsection{DV mode preparation}

The DV source uses type-II spontaneous parametric down-conversion
(SPDC) in a periodically poled KTP crystal pumped by laser pulses.
The model describes a pair of optical modes, with horizontal
polarization in \(A\) and vertical polarization in \(B\). For weak pumping,
\begin{equation}
\ket{\psi_{\mathrm{SPDC}}}_{AB}
=\sqrt{1-|\gamma|^2}\left[
\ket{0_H}_A\ket{0_V}_B
+\gamma\ket{1_H}_A\ket{1_V}_B+O(\gamma^2)\right],
\end{equation}
where \(|\gamma|\ll1\) is the pair amplitude relative to the vacuum.
A weak coherent field populates the vertical polarization in \(A\)
through a PBS,
\begin{equation}
\ket{\alpha_V}_A
=e^{-|\alpha_{\mathrm{DV}}|^2/2}
\left[\ket{0_V}_A+\alpha_{\mathrm{DV}}\ket{1_V}_A
+O(\alpha_{\mathrm{DV}}^2)\right].
\end{equation}
The leading terms of the combined DV source are therefore
\begin{equation}
\ket{\Psi}_{AB}\propto
\ket{0}_A\ket{0}_B
+\gamma\ket{H}_A\ket{1}_B
+\alpha_{\mathrm{DV}}\ket{V}_A\ket{0}_B+\cdots,
\label{eq:DVstate}
\end{equation}
where \(\ket{H}_A\equiv\ket{1_H0_V}_A\) and
\(\ket{V}_A\equiv\ket{0_H1_V}_A\).
The single photon terms correlate the polarization in \(A\) with
the photon number in \(B\). Appendix~\ref{app:source_orders} gives
the source normalization and the higher photon number terms used
in the rate calculations.

\subsubsection{CV mode preparation}

An even cat state in mode \(D\) provides the CV input to resource preparation.
Cat states can be approximated from single-mode squeezed vacuum
(SMSV) by conditional photon subtraction: one photon subtraction
produces an odd state, while two photon subtraction can produce an
even state~\cite{Dakna1997,Ourjoumtsev2006Sci,NeergaardNielsen2006,Takahashi2008PRL,Gerrits2010PRA}.
For weak squeezing, SMSV itself approximates an even
cat~\cite{Glancy2008JOSAB}.
Traveling cat states have been demonstrated by photon
subtraction~\cite{Ourjoumtsev2006Sci,NeergaardNielsen2006}, and cat
breeding has produced an even superposition with coherent amplitude
about \(1.85\)~\cite{Sychev2017NatPho}.
The preparation probabilities below are conditioned on the
availability of a normalized even cat.

A weak tap couples \(D\) to the ancillary mode \(C\), initially
in vacuum, through a BS of reflectivity \(R\ll1\)
[Fig.~\ref{fig:fig_1}(b)]. The BS operator is~\cite{Dakna1997}
\begin{equation}
\hat B_{CD}(R)
=\exp\!\left[\arcsin\sqrt R
(\hat c^\dagger\hat d-\hat c\hat d^\dagger)\right].
\end{equation}
The transmitted cat amplitude is denoted by \(\alpha\), so the
input amplitude is \(\alpha/\sqrt{1-R}\). The leading terms are
\begin{equation}
\ket{\Phi}_{CD}\propto
\ket{\mathrm{cat}_{+}}_D\ket{0}_C
+\kappa(\alpha,R)\ket{\mathrm{cat}_{-}}_D\ket{1}_C+\cdots,
\label{eq:CVstate}
\end{equation}
with
\begin{equation}
\kappa(\alpha,R)
=\sqrt{\frac{R}{1-R}}\,\alpha\,
\frac{N_+(\alpha)}{N_-(\alpha)}
\simeq\sqrt R\,\alpha\,\frac{N_+(\alpha)}{N_-(\alpha)}.
\label{eq:kappa_def}
\end{equation}
The final expression is the weak-tap approximation. The numerical
results retain the finite transmission in the first expression.
Appendix~\ref{app:source_orders} derives the terms with two
tapped photons.

\subsubsection{Heralding DV--CV correlation}

The interference of \(B\) and \(C\), followed by photon counting,
provides the resource herald. The ancillary photons are assumed
to be indistinguishable, with stable relative source phases.
The Bell measurement distinguishes
\(\ket{\Psi^\pm}_{BC}=(\ket{1,0}_{BC}\pm\ket{0,1}_{BC})/\sqrt2\).
The balanced beam splitter transforms these states as
\begin{equation}
U_{BC}^{(1/2)}\ket{\Psi^+}_{BC}=\ket{1,0}_{B'C'},
\qquad
U_{BC}^{(1/2)}\ket{\Psi^-}_{BC}=\ket{0,1}_{B'C'}.
\label{eq:BS_oneph}
\end{equation}
An ideal PNRD realizes the photon number projectors
\(\Pi_m=\ket m\!\bra m\). The retained records are
\(\Pi_1^{(B')}\otimes\Pi_0^{(C')}\) and
\(\Pi_0^{(B')}\otimes\Pi_1^{(C')}\).
These records can also arise from the source term
\(\kappa\ket{0_A,0_B,1_C}\ket{\mathrm{cat}_{-}}_D\),
which leaves \(A\) in vacuum. Photon number resolution in
\(B'\) and \(C'\) cannot distinguish this event from an intended
herald.

The projector
\(\Pi_1^{(A)}=\ket H\!\bra H+\ket V\!\bra V\)
identifies the one photon contribution to the heralded state.
Its normalized form for either ideal record is
\begin{equation}
\begin{aligned}
\ket{\psi_{AD}^{(\pm)}}
&=\frac{\Pi_1^{(A)}\,{}_{BC}\braket{\Psi^\pm|\Xi}_{ABCD}}
{\left\Vert\Pi_1^{(A)}\,{}_{BC}\braket{\Psi^\pm|\Xi}_{ABCD}\right\Vert}
\\
&=\frac{\gamma\ket H_A\ket{\mathrm{cat}_{+}}_D
\pm\alpha_{\mathrm{DV}}\kappa\ket V_A\ket{\mathrm{cat}_{-}}_D}
{\sqrt{|\gamma|^2+|\alpha_{\mathrm{DV}}\kappa|^2}}.
\end{aligned}
\label{eq:R_AD}
\end{equation}
The minus sign is compensated by a phase shift \(\pi\) of the
vertical polarization in \(A\). After this correction, both
records give the same intended resource \(\ket R_{AD}\).
The condition \(|\gamma|=|\alpha_{\mathrm{DV}}\kappa|\) gives a
balanced resource. The source phases in the calculations are chosen
so that \(\alpha\), \(\alpha_{\mathrm{DV}}\), and \(\gamma\) are real
and positive.

Let \(P_{\mathit{in}}(n_B,n_C)\) denote the joint probability of
exactly one photon in \(A\), \(n_B\) photons in \(B\), and \(n_C\)
photons in \(C\). These probabilities are calculated per source
preparation attempt from the normalized source states, as detailed
in Appendix~\ref{app:source_orders}.
The probability of preparing the intended resource with ideal
herald detectors is
\begin{equation}
P_{\mathrm{succ}}^{(R)}(1)
=P_{\mathit{in}}(1,0)+P_{\mathit{in}}(0,1)
\simeq|\gamma|^2+|\alpha_{\mathrm{DV}}\kappa|^2,
\label{eq:prob_success}
\end{equation}
where the last expression omits the common source normalization
at leading order. For the source states considered here, a balanced
beam splitter and equal detector efficiencies give equal probabilities
for the two retained ports. The resource balance is set separately by
the source amplitudes.

\subsection{Imperfection model}
\label{sec:imperfections_PNRD}

A common effective efficiency
\(\eta_{B'}=\eta_{C'}\equiv\eta\in(0,1]\)
accounts for propagation loss, coupling loss, and finite quantum
efficiency in the ancillary detection paths.
The PNRD elements are
\begin{equation}
E_m^{(\eta)}
=\sum_{k=m}^{\infty}\binom{k}{m}
\eta^m(1-\eta)^{k-m}\ket k\!\bra k,
\qquad m=0,1,2,\ldots,
\label{eq:PNRD_eta_eff}
\end{equation}
which reduce to photon number projectors at \(\eta=1\).
Dark counts are neglected and propagation in \(A\) and \(D\)
is ideal in this preparation analysis.

The source expansion retains \(n_A\leq2\) and \(n_B+n_C\leq2\),
as specified in Appendix~\ref{app:source_orders}. The retained
terms inherit their amplitudes from normalized sources and are not
renormalized after truncation. The accepted detector records are
\(E_1^{(\eta)}\otimes E_0^{(\eta)}\) and
\(E_0^{(\eta)}\otimes E_1^{(\eta)}\).
The source terms below determine the one photon resource and
the additional events entering the total herald count.

\begin{itemize}
\item[(i)] \textit{Single photon originating from \(B\) or \(C\).}
For the intended source terms with one photon in \(A\), these
alternatives interfere coherently and prepare Eq.~\eqref{eq:R_AD}.
Summing both retained ports gives
\begin{equation}
P_{\mathrm{succ}}^{(R)}(\eta)
=\eta\left[P_{\mathit{in}}(1,0)+P_{\mathit{in}}(0,1)\right].
\label{eq:P_succ_final}
\end{equation}

\item[(ii)] \textit{Two photons originating from \(B\).}
Two SPDC pairs produce \(\ket{2_H}_A\ket2_B\).
If one ancillary photon is lost, this component can produce a
retained record while leaving two photons in \(A\).
Their contribution to the total herald count is included in
\(P_{2A}\), defined below.

\item[(iii)] \textit{Two photons originating from \(C\).}
Subtracting two photons leaves an even cat in \(D\).
Exactly one of the two ancillary photons is registered with
probability \(p_{2\to1}(\eta)=2\eta(1-\eta)\).
For one photon in \(A\), the corresponding contribution is
\begin{equation}
\rho_{\mathrm{sep}}^{(V)}
=\ket V\!\bra V\otimes
\ket{\mathrm{cat}_{+}}\!\bra{\mathrm{cat}_{+}},
\label{eq:rho_sep_Vcatp_final}
\end{equation}
with probability
\begin{equation}
P_{\mathrm{sep}}^{(V)}
=p_{2\to1}(\eta)P_{\mathit{in}}(0,2).
\label{eq:P_sep_Vcatp_final}
\end{equation}

\item[(iv)] \textit{Single photons originating from both \(B\) and \(C\).}
Pair generation leaves a \(H\) photon in \(A\), while photon
subtraction leaves an odd cat in \(D\).
The corresponding one photon contribution populates
\begin{equation}
\rho_{\mathrm{sep}}^{(H)}
=\ket H\!\bra H\otimes
\ket{\mathrm{cat}_{-}}\!\bra{\mathrm{cat}_{-}},
\label{eq:rho_sep_Hcatp_final}
\end{equation}
with probability
\begin{equation}
P_{\mathrm{sep}}^{(H)}
=p_{2\to1}(\eta)P_{\mathit{in}}(1,1).
\label{eq:P_sep_Hcatp_final}
\end{equation}

\item[(v)] \textit{Vacuum in \(A\).}
A photon tapped into \(C\) can produce a retained record while the
DV source leaves \(A\) empty. Two tapped photons can give the same
record when one is lost. These contributions leave odd and even
cats in \(D\), respectively, with probabilities
\(P_{\mathrm{vac}}^{(-)}\) and \(P_{\mathrm{vac}}^{(+)}\)
given in Eq.~\eqref{eq:Pvac_herald}.
The single tapped photon contribution remains at unit detector efficiency.
\end{itemize}

The one photon resource contains both the populations represented
by \(\rho_{\mathrm{sep}}^{(H,V)}\) and coherence between their
preparation amplitudes. This coherence survives when the detection
record and the state in the lost modes are identical for the two
contributions. After the outcome-dependent phase correction, the
normalized one photon state for the real positive source amplitudes
used here is
\begin{equation}
\begin{aligned}
\rho_{AD}=\frac{1}{P_1}\Bigg[&
P_{\mathrm{succ}}^{(R)}(\eta)\ket R\!\bra R
+P_{\mathrm{sep}}^{(V)}\rho_{\mathrm{sep}}^{(V)}
+P_{\mathrm{sep}}^{(H)}\rho_{\mathrm{sep}}^{(H)}
\\
&+\sqrt{\frac{P_{\mathrm{sep}}^{(H)}P_{\mathrm{sep}}^{(V)}}{2}}
\left(\ket H\!\bra V\otimes
\ket{\mathrm{cat}_{-}}\!\bra{\mathrm{cat}_{+}}
+\mathrm{H.c.}\right)\Bigg],
\end{aligned}
\label{eq:rho_mixed_main}
\end{equation}
where
\begin{equation}
P_1=P_{\mathrm{succ}}^{(R)}(\eta)
+P_{\mathrm{sep}}^{(V)}+P_{\mathrm{sep}}^{(H)}.
\label{eq:one_photon_herald_probability}
\end{equation}
Appendix~\ref{app:source_orders} derives the coherence term,
whose zero trace leaves \(P_1\) unchanged.

The full source expansion also contains two photons in \(A\)
accompanied by either one or two ancillary photons. Their joint
probability with a retained herald is \(P_{2A}\), given in
Eq.~\eqref{eq:P2A_herald}. Together with the vacuum and one photon
contributions, these events give the total heralding probability
and the DV heralding efficiency,
\begin{equation}
P_{\mathrm{herald}}=P_{\mathrm{vac}}+P_1+P_{2A},
\qquad
\eta_h=\Pr(n_A=1\mid\mathrm{herald})
=\frac{P_1}{P_{\mathrm{herald}}},
\label{eq:herald_total_efficiency}
\end{equation}
with \(P_{\mathrm{vac}}=P_{\mathrm{vac}}^{(-)}+P_{\mathrm{vac}}^{(+)}\).
The ratio \(P_{\mathrm{succ}}^{(R)}/P_{\mathrm{herald}}\) counts
only the intended resource contribution, whereas \(\eta_h\) also
includes the unwanted contributions with one photon in \(A\).
At leading order in the weak source amplitudes,
\begin{equation}
\eta_h\simeq
\frac{|\gamma|^2+|\alpha_{\mathrm{DV}}\kappa|^2}
{|\kappa|^2+|\gamma|^2+|\alpha_{\mathrm{DV}}\kappa|^2}
=\frac{2|\alpha_{\mathrm{DV}}|^2}{1+2|\alpha_{\mathrm{DV}}|^2}
\quad\text{for }|\gamma|=|\alpha_{\mathrm{DV}}\kappa|.
\label{eq:eta_h_leading}
\end{equation}
For \(|\alpha_{\mathrm{DV}}|=0.20\), this estimate is about
\(7.4\%\). The common herald detector efficiency cancels in this
order; improving it does not remove the vacuum contribution.
Increasing seed amplitude while maintaining resource balance
raises \(\eta_h\) in the weak seed regime, but also increases the
probability of more than one photon in \(A\).
The vacuum is orthogonal to the dual-rail logical subspace and represents an erasure, identifiable by measuring the total photon number.

\begin{table}[t]
\centering
\caption{Fixed preparation parameters. Here
\(\alpha_{\mathrm{cat}}=\alpha\) is the transmitted cat amplitude
and \(R_{\mathrm{tap}}=R\). Source amplitudes are real and positive,
with \(\gamma=\alpha_{\mathrm{DV}}\kappa\).
The finite-transmission expression in Eq.~\eqref{eq:kappa_def}
is used in the calculations. Displayed amplitudes are rounded.}
\vspace{0.5ex}
\begin{tabular}{lcl}
\hline\hline
\textbf{Quantity} & \textbf{Symbol} & \textbf{Value} \\
\hline
SPDC gain & \(|\gamma|\) & \(0.017179\) \\
DV seed amplitude & \(\alpha_{\mathrm{DV}}\) & \(0.20\) \\
Transmitted cat amplitude & \(\alpha_{\mathrm{cat}}\) & \(0.80\) \\
Tapping reflectivity & \(R_{\mathrm{tap}}\) & \(0.02\) \\
Subtraction amplitude & \(|\kappa|\) & \(0.085897\) \\
\hline\hline
\end{tabular}
\label{tab:prep_params_fixed}
\end{table}

\begin{table*}[t]
\centering
\caption{Probabilities per preparation attempt, summed over both
heralding ports, at \(\eta=0.85\). The source expansion retains
\(n_A\leq2\) and \(n_B+n_C\leq2\), with normalized input sources
and no renormalization after truncation.
The populations \(P_{\mathit{in}}\) retain exactly one photon in
\(A\), as defined in Eq.~\eqref{eq:app_ancillary_population}.
The calculation is conditioned on the availability of the input
even cat. Parameters are those of Table~\ref{tab:prep_params_fixed};
displayed values are rounded.}
\vspace{0.5ex}
\begin{tabular}{lcc}
\hline\hline
\textbf{Contribution} & \textbf{Probability expression}
& \textbf{Value at \(\eta=0.85\)} \\
\hline
Intended single photon &
\(P_{\mathrm{succ}}^{(R)}=\eta[P_{\mathit{in}}(1,0)+P_{\mathit{in}}(0,1)]\) &
\(4.783\times10^{-4}\) \\[0.35em]
\(V\otimes\mathrm{cat}_{+}\) population &
\(P_{\mathrm{sep}}^{(V)}=p_{2\to1}(\eta)P_{\mathit{in}}(0,2)\) &
\(8.295\times10^{-7}\) \\[0.35em]
\(H\otimes\mathrm{cat}_{-}\) population &
\(P_{\mathrm{sep}}^{(H)}=p_{2\to1}(\eta)P_{\mathit{in}}(1,1)\) &
\(5.294\times10^{-7}\) \\[0.35em]
Vacuum in \(A\), odd cat &
\(P_{\mathrm{vac}}^{(-)}\), Eq.~\eqref{eq:Pvac_herald} &
\(5.979\times10^{-3}\) \\[0.35em]
Vacuum in \(A\), even cat &
\(P_{\mathrm{vac}}^{(+)}\), Eq.~\eqref{eq:Pvac_herald} &
\(2.074\times10^{-5}\) \\[0.35em]
Two photons in \(A\) &
\(P_{2A}\), Eq.~\eqref{eq:P2A_herald} &
\(1.441\times10^{-5}\) \\[0.35em]
\hline
One photon in \(A\), total &
\(P_1=P_{\mathrm{succ}}^{(R)}+P_{\mathrm{sep}}^{(V)}+P_{\mathrm{sep}}^{(H)}\) &
\(4.797\times10^{-4}\) \\[0.35em]
Total heralding probability &
\(P_{\mathrm{herald}}=P_{\mathrm{vac}}+P_1+P_{2A}\) &
\(6.494\times10^{-3}\) \\[0.35em]
DV heralding efficiency &
\(\eta_h=P_1/P_{\mathrm{herald}}\) &
\(7.387\times10^{-2}\) \\[0.25em]
\hline\hline
\end{tabular}
\label{tab:rates_total}
\end{table*}

Table~\ref{tab:rates_total} distinguishes conditional state quality
from the probability of supplying a DV photon.
Within the one photon contribution, the intended resource accounts
for \(P_{\mathrm{succ}}^{(R)}/P_1\simeq99.72\%\).
The complete retained ensemble is dominated by vacuum in \(A\),
which accounts for approximately \(92.39\%\) of the heralds.
The one photon and two photon fractions are approximately
\(7.39\%\) and \(0.222\%\), respectively.
The intended resource alone accounts for about \(7.37\%\) of
ancillary heralds. Vacuum in \(A\) therefore accounts for most of the
reduction in DV heralding efficiency.

\subsection{Resource state analysis}
\label{subsec:analysis-fixed}

Resource characterization uses the CV state in \(D\) conditioned
on a polarization projection in \(A\). The polarization
measurement is taken to select exactly one photon, so the state
entering this calculation is \(\rho_{AD}\) in
Eq.~\eqref{eq:rho_mixed_main}. The projections
\(\Pi\in\{H,V,D,A,R,L\}\) probe its populations and coherence, with
\(\ket{D/A}=(\ket H\pm\ket V)/\sqrt2\) and
\(\ket{R/L}=(\ket H\pm i\ket V)/\sqrt2\).
The conditional CV state is
\begin{equation}
\rho_{D|\Pi}
=\frac{\Tr_A[(\ket\Pi\!\bra\Pi\otimes\openone_D)\rho_{AD}]}
{\Tr[(\ket\Pi\!\bra\Pi\otimes\openone_D)\rho_{AD}]}.
\label{eq:rhoD_cond}
\end{equation}
The denominator is the probability of the selected polarization
within the one photon resource. Multiplication by \(\eta_h\)
gives its probability per ancillary herald, while multiplication
by \(P_1\) gives the joint probability per preparation attempt.
The efficiency varied below is that of the ancillary PNRDs;
polarization selection in \(A\) and propagation in \(D\) remain ideal.
For the parameters of Table~\ref{tab:prep_params_fixed} at
\(\eta=0.85\), each selected polarization outcome on a chosen basis
occurs with probability approximately \(3.7\%\) per ancillary herald
or \(2.40\times10^{-4}\) per preparation attempt.

For a projection in \(\ket\Pi=a\ket H+b\ket V\), the ideal
target is the normalized state \(\langle\Pi|R\rangle_{AD}\).
For balanced resource with equal coefficient phases,
\(\ket{\mathrm{cat}_\Pi}=a^*\ket{\mathrm{cat}_{+}}
+b^*\ket{\mathrm{cat}_{-}}\).
The overlap fidelity is
\(F_\Pi=\langle\mathrm{cat}_\Pi|\rho_{D|\Pi}|\mathrm{cat}_\Pi\rangle\).
The Wigner function is evaluated using displaced parity,
\begin{equation}
W_D(\beta)=\frac{2}{\pi}\Tr\!\left[
\rho_{D|\Pi}D(\beta)(-1)^{\hat n}D^\dagger(\beta)\right],
\label{eq:wigner_def}
\end{equation}
where \(D(\beta)=e^{\beta\hat d^\dagger-\beta^*\hat d}\),
\(\hat n=\hat d^\dagger\hat d\), and \(\beta=(x+ip)/\sqrt2\).
The plotted function is \(W_D(x,p)=W_D(\beta)/2\), normalized
with respect to \(dx\,dp\).

\begin{figure*}[t]
\centering
\begin{minipage}[t]{0.56\textwidth}
\centering
\begin{overpic}[width=\linewidth]{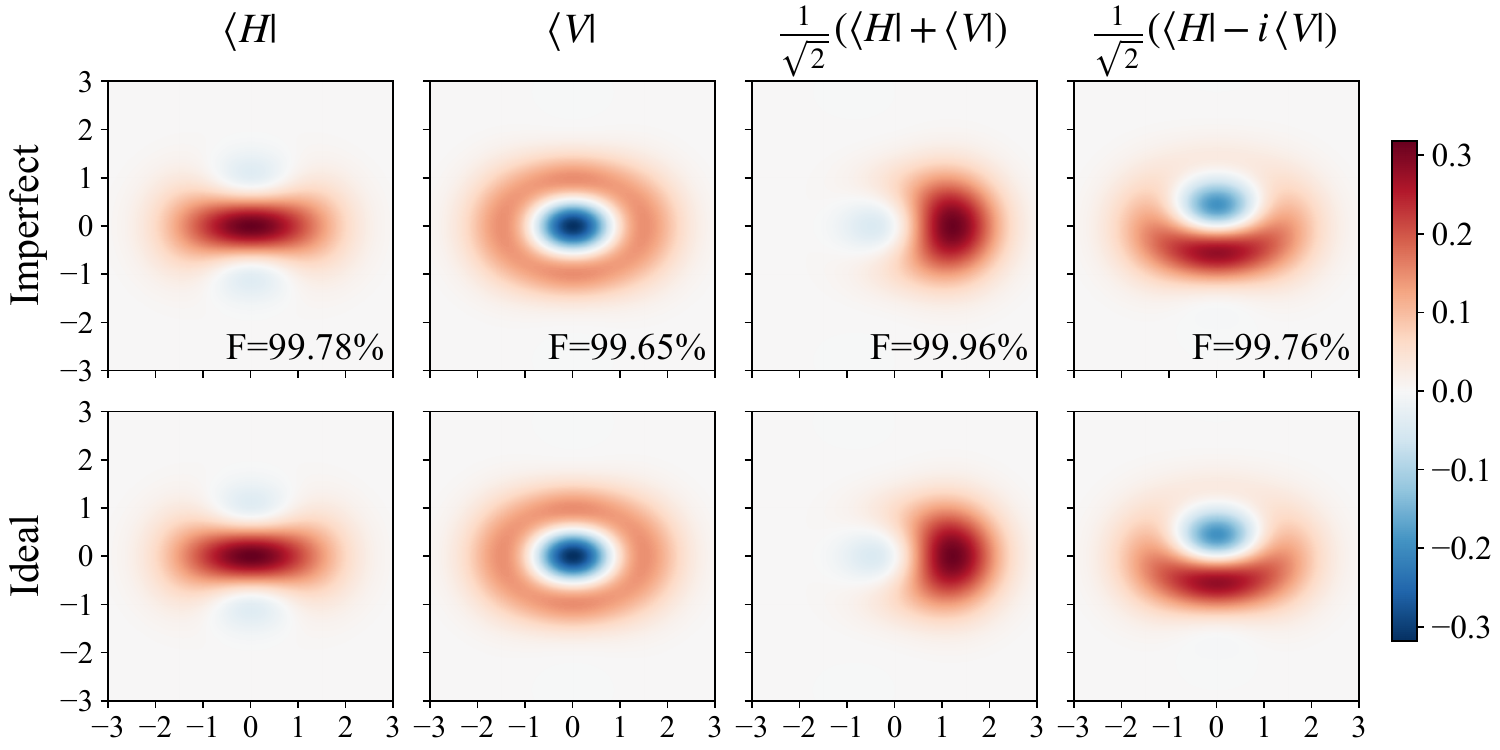}
  \put(0,50){\bfseries (a)}
\end{overpic}
\end{minipage}\hfill
\begin{minipage}[t]{0.42\textwidth}
\centering
\begin{overpic}[width=\linewidth]{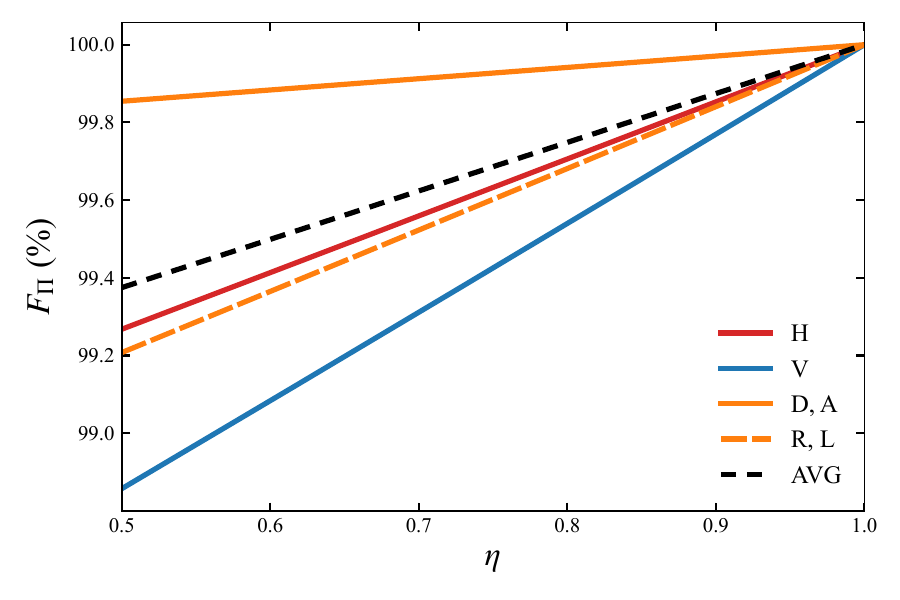}
  \put(-1.5,65){\bfseries (b)}
\end{overpic}
\end{minipage}
\caption{\textbf{(a)} Conditional Wigner functions of \(D\) for
polarization projections \(H,V,D,R\) in \(A\).
The upper and lower rows correspond to \(\eta=0.85\) and
\(\eta=1\), respectively. All panels share the same color scale;
the displayed fidelities are overlaps with the corresponding ideal
conditional states. \textbf{(b)} Conditional fidelities for all
six polarization projections versus the common efficiency of the
two heralding PNRDs. The \(D,A\) and \(R,L\) pairs are shown
separately. The dashed black curve is the arithmetic mean over
all six projections. Source parameters are given in
Table~\ref{tab:prep_params_fixed}. Polarization selection in \(A\)
and propagation in \(D\) are ideal.}
\label{fig:fig_2}
\end{figure*}

Figure~\ref{fig:fig_2}(a) presents the conditional Wigner functions
for the parameters in Table~\ref{tab:prep_params_fixed}.
At \(\eta=0.85\), the parity and interference features remain
close to those of the ideal conditional states. The fidelities are
\(F_H=99.78\%\), \(F_V=99.65\%\),
\(F_D=F_A=99.96\%\), and \(F_R=F_L=99.76\%\).

The fidelity ordering follows from the populations and coherence
in Eq.~\eqref{eq:rho_mixed_main}. An \(H\) projection retains half
of the balanced intended contribution and all of the
\(P_{\mathrm{sep}}^{(H)}\) contribution, whose odd cat is orthogonal
to the even target. The projection \(V\) has the analogous
opposite-parity contribution. Consequently,
\begin{equation}
F_H=\frac{P_{\mathrm{succ}}^{(R)}}
{P_{\mathrm{succ}}^{(R)}+2P_{\mathrm{sep}}^{(H)}},
\qquad
F_V=\frac{P_{\mathrm{succ}}^{(R)}}
{P_{\mathrm{succ}}^{(R)}+2P_{\mathrm{sep}}^{(V)}}.
\label{eq:resource_basis_fidelities}
\end{equation}
For the balanced source,
\(P_{\mathrm{sep}}^{(V)}/P_{\mathrm{sep}}^{(H)}
=[2\tanh^2(|\alpha|^2)]^{-1}\).
This ratio is approximately \(1.57\) at \(\alpha=0.8\), giving
\(F_V<F_H\). For superposition projections,
\begin{align}
F_D=F_A
&=\frac{P_{\mathrm{succ}}^{(R)}
+\tfrac12(P_{\mathrm{sep}}^{(H)}+P_{\mathrm{sep}}^{(V)})
+\sqrt{P_{\mathrm{sep}}^{(H)}P_{\mathrm{sep}}^{(V)}/2}}{P_1},
\nonumber\\
F_R=F_L
&=\frac{P_{\mathrm{succ}}^{(R)}
+\tfrac12(P_{\mathrm{sep}}^{(H)}+P_{\mathrm{sep}}^{(V)})
-\sqrt{P_{\mathrm{sep}}^{(H)}P_{\mathrm{sep}}^{(V)}/2}}{P_1}.
\label{eq:resource_superposition_fidelities}
\end{align}
The retained coherence contributes with opposite signs for the
linear and circular superpositions. For the parameters in
Table~\ref{tab:prep_params_fixed} at \(\eta=0.85\),
the resulting ordering is \(F_{D/A}>F_H>F_{R/L}>F_V\).

Figure~\ref{fig:fig_2}(b) shows the dependence of the conditional
fidelities on the common herald detector efficiency
\(\eta\in[0.50,1.00]\), with all other parameters fixed at the
values in Table~\ref{tab:prep_params_fixed}.
The unwanted contributions from two ancillary photons scale as
\(\eta(1-\eta)\),
whereas the intended contribution scales as \(\eta\).
Their relative contribution therefore increases as the detector
efficiency decreases. At \(\eta=0.50\),
\(\{F_H,F_V,F_{D/A},F_{R/L}\}
\simeq\{99.27\%,98.86\%,99.85\%,99.21\%\}\).
The arithmetic mean over the six projections,
\(\bar F=\tfrac16\sum_\Pi F_\Pi\), is \(99.81\%\) at
\(\eta=0.85\) and \(99.37\%\) at \(\eta=0.50\).
All conditional fidelities approach unity as \(\eta\to1\),
when the PNRDs reject events with two incident ancillary photons.

The resource BSM provides a separate preparation herald, defined
by exactly one detected photon in \((B',C')\), leaving
\((A,D)\) unmeasured. This distinguishes the ancillary preparation
signal from the DV detection used to characterize polarization--cat
entanglement in ~\cite{sychev_NatComm2018,Xu2025}.
With ideal number resolving detection, the records \((1,0)\)
and \((0,1)\) resolve the single photon Bell states
\(\ket{\Psi^\pm}_{BC}\) and exclude ancillary multiphoton
contributions. Threshold detection cannot impose the same
condition, since it does not distinguish one photon from several
arriving at the same detector. Finite efficiency allows
multiphoton emissions with undetected photons to produce the
retained records; their populations and surviving coherence
contribute to the conditional resource.
The source contribution with vacuum in \(A\) satisfies the same
single photon heralding condition as the intended resource and
is therefore retained even at unit detector efficiency. The preparation analysis therefore determines the resource state within the one photon subspace of \(A\), together with the DV heralding efficiency
\(\eta_h=P_1/P_{\mathrm{herald}}\), which gives the probability
of exactly one photon in \(A\) per retained ancillary herald.

\section{DV$\boldsymbol{\to}$CV Teleportation}
\label{sec:DVtoCV}

The hybrid resource of Sec.~\ref{sec:resource_prep} transfers an
unknown polarization qubit to a CV cat qubit through a polarization
Bell measurement in the input mode \(\mathit{in}\) and resource mode
\(A\). A retained Bell record, followed by the corresponding phase
correction, prepares the teleported state in mode \(D\).

\subsection{Ideal case}
\label{subsec:DVtoCV-ideal}

\begin{figure}[t]
\centering
\includegraphics[width=8cm]{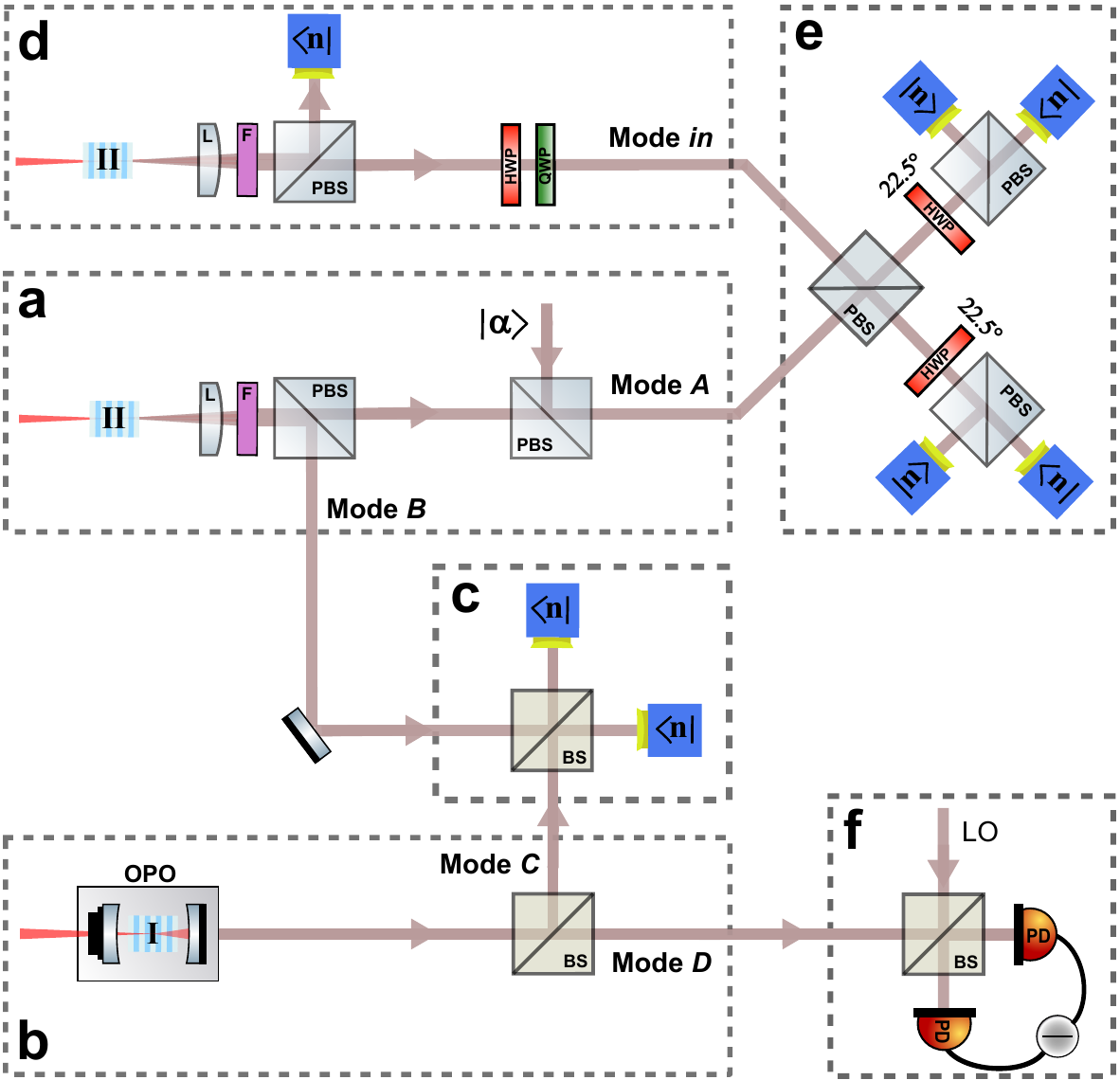}
\caption{DV$\!\to$CV teleportation protocol.
(a--c) Resource preparation described in Sec.~\ref{sec:resource_prep}.
(d) Preparation of the input polarization qubit
\(\ket{\chi}_{\mathit{in}}=a\ket{H}_{\mathit{in}}+b\ket{V}_{\mathit{in}}\).
(e) Polarization Bell measurement on \((\mathit{in},A)\) using
polarizing beam splitters, diagonal-basis polarization analysis,
and PNRDs. The retained coincidence records identify the
\(\Phi^{\pm}\) outcomes, as described in the main text.
(f) Homodyne tomography of the teleported state in mode \(D\).
}
\label{fig:fig_3}
\end{figure}

Figure~\ref{fig:fig_3} shows the proposed DV$\!\to$CV teleportation
scheme. Panels~(a--c) summarize the preparation of the hybrid resource
in modes \((A,D)\). In panel~(d), detection of the idler photon from
SPDC heralds a single photon in mode \(\mathit{in}\), whose
polarization is prepared in the state
\begin{equation}
\ket{\chi}_{\mathit{in}}
=a\ket{H}_{\mathit{in}}+b\ket{V}_{\mathit{in}},
\qquad |a|^{2}+|b|^{2}=1.
\label{eq:DVin_def_ideal}
\end{equation}

In panel~(e), the modes \(\mathit{in}\) and \(A\) undergo a polarization
Bell measurement using passive linear optics and polarization-resolved
photon-number detection. For polarization qubits without auxiliary
photons or additional entangled degrees of freedom, passive linear
optics and photon counting do not permit deterministic discrimination
of all four Bell states~\cite{Kok2007RMP}. The analyzer considered here
identifies the two outcomes
\begin{equation}
\ket{\Phi^{\pm}}_{\mathit{in},A}
=\frac{1}{\sqrt{2}}
\left(\ket{H}_{\mathit{in}}\ket{H}_{A}
\pm\ket{V}_{\mathit{in}}\ket{V}_{A}\right).
\label{eq:Phi_pm}
\end{equation}

For one photon in each input mode, the polarizing beam splitter routes
the \(HH\) and \(VV\) components to separate output ports, whereas
the \(HV\) and \(VH\) components place both photons in the same port.
Retaining exactly one detected photon in each output port therefore
selects the \(\Phi\) subspace, while other outcomes are discarded. Subsequent polarization analysis on the
diagonal basis distinguishes the two signs through the records
\begin{align}
\Phi^{+}&:\ (d_{1},d_{2})\ \text{or}\ (a_{1},a_{2}), \\
\Phi^{-}&:\ (d_{1},a_{2})\ \text{or}\ (a_{1},d_{2}),
\end{align}
where \(d_i\) and \(a_i\) denote single-photon detections in the
diagonal and anti-diagonal polarization channels of the output port \(i\).
These assignments assume that the relative optical phases introduced
by the analyzer are fixed and compensated.
The ideal analysis assumes unit detector efficiency, indistinguishable
photons in the interfering modes, and no dark counts.

The normalized intended resource state is
\begin{equation}
\ket{R}_{AD}
=\frac{
\gamma\ket{H}_{A}\ket{\mathrm{cat}_{+}}_{D}
+\alpha_{\mathrm{DV}}\kappa\ket{V}_{A}\ket{\mathrm{cat}_{-}}_{D}
}{\sqrt{|\gamma|^{2}+|\alpha_{\mathrm{DV}}\kappa|^{2}}}.
\label{eq:R_gamma_kappa_alphaDV}
\end{equation}
For \(|\gamma|=|\alpha_{\mathrm{DV}}\kappa|\), with the relative
source phase compensated, this becomes
\[
\ket{R}_{AD}
=\frac{\ket{H}_{A}\ket{\mathrm{cat}_{+}}_{D}
+\ket{V}_{A}\ket{\mathrm{cat}_{-}}_{D}}{\sqrt{2}}.
\]
The even and odd cat states are orthogonal by photon-number parity,
so this balanced resource is maximally entangled within the logical
polarization--cat subspace.

The joint input state is
\begin{equation}
\ket{\Omega}_{\mathit{in},AD}
=\ket{\chi}_{\mathit{in}}\otimes\ket{R}_{AD}.
\label{eq:Omega_joint}
\end{equation}
Projection onto a retained Bell outcome prepares the unnormalized
state
\begin{equation}
\ket{\psi^{(B)}}_{D}
=\left({}_{\mathit{in},A}\!\bra{B}\otimes\openone_D\right)
\ket{\Omega}_{\mathit{in},AD},
\qquad B\in\{\Phi^{+},\Phi^{-}\}.
\label{eq:cond_proj_B}
\end{equation}
For the balanced resource, the two projections give
\begin{equation}
\ket{\psi^{(\Phi^{\pm})}}_{D}
=\frac{1}{2}
\left(a\ket{\mathrm{cat}_{+}}_{D}
\pm b\ket{\mathrm{cat}_{-}}_{D}\right).
\label{eq:phi_Phi_pm}
\end{equation}
Therefore, each outcome occurs with probability \(1/4\), and retaining
both outcomes gives a Bell-measurement success probability of \(1/2\),
conditional on the intended resource and the single-photon input.

For the \(\Phi^-\) outcome, the phase-space rotation
\(P_D=e^{i\pi\hat d^{\dagger}\hat d}\) changes the sign of the odd
cat state while leaving the even cat state unchanged. The required
operations are thus
\begin{center}
\renewcommand{\arraystretch}{1.2}
\begin{tabular}{c|cc}
Bell outcome \(B\) & \(\Phi^+\) & \(\Phi^-\) \\
\hline
Operation on \(D\) & \(\openone\) & \(P_D\)
\end{tabular}
\end{center}
After the appropriate operation and normalization, both outcomes give
\begin{equation}
\ket{\psi_{\mathrm{tel}}}_{D}
=a\ket{\mathrm{cat}_{+}}_{D}
+b\ket{\mathrm{cat}_{-}}_{D}.
\label{eq:psi_tel_final}
\end{equation}
The protocol therefore implements conditional mappings
\(\ket{H}\mapsto\ket{\mathrm{cat}_{+}}\) and
\(\ket{V}\mapsto\ket{\mathrm{cat}_{-}}\), transferring the input
polarization superposition to the cat-state basis of the mode \(D\).

\subsection{Non-ideal case with loss}
\label{subsec:DVtoCV-nonideal}

Resource heralding follows the detector model of
Sec.~\ref{sec:imperfections_PNRD}, with efficiency \(\eta\).
The four PNRDs in the polarization analyzer have a common efficiency
\(\eta_A\), and the retained records are the four
\(\Phi^{\pm}\) coincidences specified above. The input contains
exactly one photon before detection loss. Dark counts, propagation
loss in \(D\), and distinguishability between interfering photons
are neglected.

The polarization Bell measurement acts on the complete state
conditioned on the ancillary herald. The vacuum in \(A\) cannot produce
a coincidence with the single photon input. For one photon in \(A\),
both photons must be detected, giving the factor \(\eta_A^2\).
The one photon contribution is determined by the normalized resource
in Eq.~\eqref{eq:rho_mixed_main}.

Two photons in \(A\) can produce a retained record when
one of the three incident photons is lost, either from \(A\) or
from the input mode.
The two photon components give false-positive populations
\(P_{\mathrm{fp}}^{(\pm)}(a,b)\) in the even and odd cat states,
with projectors
\(\rho_{\pm}=\ket{\mathrm{cat}_{\pm}}\!\bra{\mathrm{cat}_{\pm}}\).
Appendix~\ref{app:pol_bsm_falsepos} derives
these false-positive contributions from the source expansion of
Appendix~\ref{app:source_orders}.
Their surviving coherence also contributes to the conditional output.

After outcome-dependent phase correction, the intended resource
gives
\begin{equation}
\ket{\psi_{\mathrm{tel}}}
=a\ket{\mathrm{cat}_{+}}+b\ket{\mathrm{cat}_{-}}.
\label{eq:psi_tel_nonideal}
\end{equation}
Its contribution to the combined ensemble \(\Phi^{\pm}\) is
\(\eta_A^2P_{\mathrm{succ}}^{(R)}(\eta)/2\).
The factor \(1/2\) is the Bell selection probability derived in
Eq.~\eqref{eq:phi_Phi_pm}. The product state
\(\rho_{\mathrm{sep}}^{(V)}\) contributes when the input photon
is \(V\), with probability \(|b|^2\). For
\(\rho_{\mathrm{sep}}^{(H)}\), the input must be \(H\), giving
\(|a|^2\).
Combining these contributions with the false positives and their
retained coherence gives
\begin{gather}
\begin{aligned}
\rho_{\mathrm{out}}=\frac{1}{P_{\Pi}(a,b)}\Bigg[&
\frac{\eta_A^2P_{\mathrm{succ}}^{(R)}(\eta)}{2}
\ket{\psi_{\mathrm{tel}}}\!\bra{\psi_{\mathrm{tel}}}
\\
&+\left(\eta_A^2|b|^2P_{\mathrm{sep}}^{(V)}
+P_{\mathrm{fp}}^{(+)}(a,b)\right)\rho_+
+\left(\eta_A^2|a|^2P_{\mathrm{sep}}^{(H)}
+P_{\mathrm{fp}}^{(-)}(a,b)\right)\rho_-
\\
&+\Gamma(a,b)\ket{\mathrm{cat}_{+}}\!\bra{\mathrm{cat}_{-}}
+\Gamma^*(a,b)\ket{\mathrm{cat}_{-}}\!\bra{\mathrm{cat}_{+}}
\Bigg],
\end{aligned}
\label{eq:rho_out_mix_real}
\\[0.5ex]
P_{\Pi}(a,b)
=\eta_A^2\left[\frac{P_{\mathrm{succ}}^{(R)}(\eta)}{2}
+|b|^2P_{\mathrm{sep}}^{(V)}+|a|^2P_{\mathrm{sep}}^{(H)}\right]
+P_{\mathrm{fp}}^{(+)}(a,b)+P_{\mathrm{fp}}^{(-)}(a,b).
\label{eq:P_Phi_norm}
\end{gather}
The coefficient \(\Gamma(a,b)\), given in
Eq.~\eqref{eq:DVtoCV_extra_coherence}, combines the resource
coherence in Eq.~\eqref{eq:rho_mixed_main} with the coherence between
indistinguishable false-positive amplitudes. The corresponding
off-diagonal terms have zero trace because the even and odd cat
states are orthogonal and therefore do not contribute to
\(P_{\Pi}(a,b)\).

Here, \(P_{\Pi}(a,b)\) is the probability of a retained
teleportation record per resource preparation attempt,
conditioned on the availability of the input photon and the
even cat source state. The corresponding probability per
ancillary herald is \(P_{\Pi}(a,b)/P_{\mathrm{herald}}\).
The DV heralding efficiency
\(\eta_h=P_1/P_{\mathrm{herald}}\) gives the probability of
exactly one photon in \(A\) conditioned on the ancillary
herald. Bell selection and detector efficiency determine the
retained fraction of this one photon contribution.
False-positive events originating from two photons in \(A\)
contribute to \(P_{\Pi}(a,b)\) through the additional terms
\(P_{\mathrm{fp}}^{(+)}(a,b)\) and
\(P_{\mathrm{fp}}^{(-)}(a,b)\).

\subsection{Analysis}

\begin{figure*}[t]
\centering
\begin{minipage}[t]{0.85\textwidth}
\begin{minipage}[t]{0.48\textwidth}
\centering
\begin{overpic}[width=\linewidth]{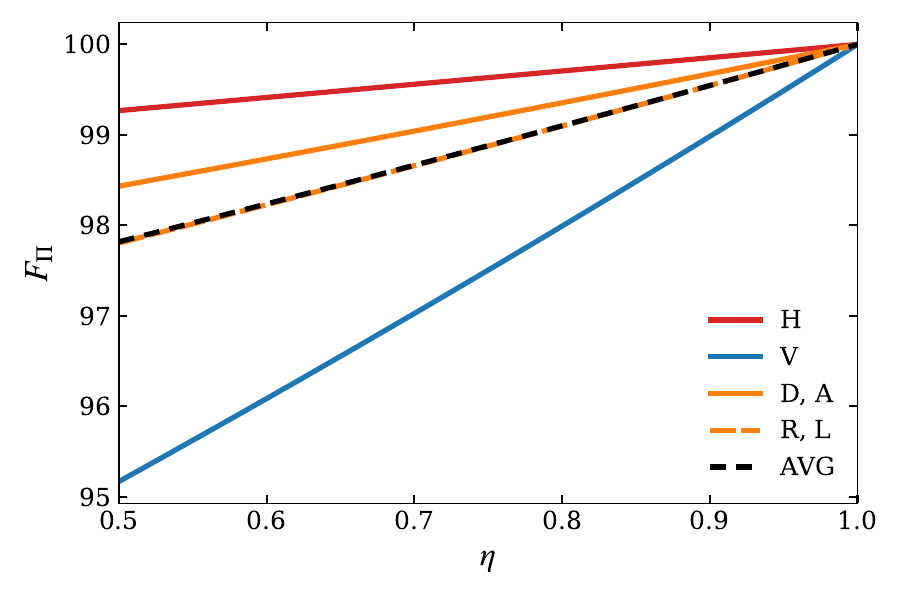}
  \put(-2.5,60){\bfseries (a)}
\end{overpic}
\end{minipage}\hfill
\begin{minipage}[t]{0.48\textwidth}
\centering
\begin{overpic}[width=\linewidth]{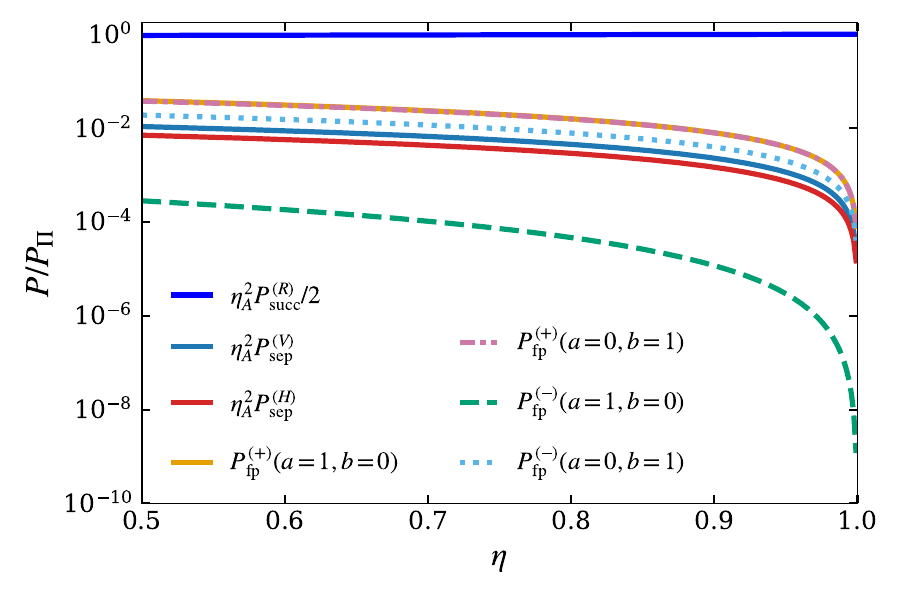}
  \put(-2.5,60){\bfseries (b)}
\end{overpic}
\end{minipage}
\end{minipage}
\caption{%
(a) Conditional DV$\!\to$CV teleportation fidelities, expressed as
percentages, versus the common efficiency parameter
\(\eta_{B'}=\eta_{C'}=\eta_A\equiv\eta\).
The calculation includes the resource components in
Eq.~\eqref{eq:rho_mixed_main} and the false-positive contributions of
Appendix~\ref{app:pol_bsm_falsepos}. Fidelity is defined as the
overlap with \(\ket{\psi_{\mathrm{tel}}}\) in
Eq.~\eqref{eq:psi_tel_final}. The \(D,A\) and \(R,L\) pairs are shown separately; AVG denotes the arithmetic mean over the six inputs.
(b) Normalized contributions to the retained output.
The intended contribution is
\([\eta_A^2P_{\mathrm{succ}}^{(R)}/2]/P_{\Pi,\mathrm{ref}}\), where
\(P_{\Pi,\mathrm{ref}}=[P_{\Pi}(H)+P_{\Pi}(V)]/2\).
The separable contributions are
\(\eta_A^2P_{\mathrm{sep}}^{(H)}/P_{\Pi}(H)\) and
\(\eta_A^2P_{\mathrm{sep}}^{(V)}/P_{\Pi}(V)\).
Each false-positive contribution
\(P_{\mathrm{fp}}^{(\pm)}(H)\) or
\(P_{\mathrm{fp}}^{(\pm)}(V)\) is divided by the normalization
for the corresponding input. Here \(H\) and \(V\) denote
\((a,b)=(1,0)\) and \((0,1)\), respectively.
The curves compare contributions for these inputs and the stated
reference normalization. The point \(\eta=1\), at which the error
contributions vanish in this model, is omitted from the logarithmic
plot.
}
\label{fig:fig_4}
\end{figure*}

Figure~\ref{fig:fig_4} summarizes the DV$\!\to$CV teleportation
conditioned on the combined \(\Phi^{\pm}\) records, with the
appropriate phase correction applied to \(\Phi^-\).
Both panels use \(\eta_{B'}=\eta_{C'}=\eta_A\equiv\eta\)
and the source parameters of Table~\ref{tab:prep_params_fixed}.
The fidelity is the state overlap,
\(F(a,b)=\bra{\psi_{\mathrm{tel}}}\rho_{\mathrm{out}}
\ket{\psi_{\mathrm{tel}}}\).
The orthogonality of the even and odd cats gives
\begin{equation}
1-F(a,b)=\frac{
|a|^2\left(\eta_A^2|a|^2P_{\mathrm{sep}}^{(H)}+P_{\mathrm{fp}}^{(-)}(a,b)\right)
+|b|^2\left(\eta_A^2|b|^2P_{\mathrm{sep}}^{(V)}+P_{\mathrm{fp}}^{(+)}(a,b)\right)
-2\operatorname{Re}[a^*b\,\Gamma(a,b)]}{P_{\Pi}(a,b)}.
\label{eq:DVtoCV_infidelity_coherent}
\end{equation}
The fidelity depends on both the additional populations and their
retained coherence.

The fidelities in Fig.~\ref{fig:fig_4}(a) increase monotonically
over \(0.50\leq\eta\leq1\) and approach unity as the modeled
error contributions vanish. For \(0.50\leq\eta<1\), the ordering is
\(F_H>F_{D/A}>F_{R/L}>F_V\). At \(\eta=0.85\),
\begin{equation}
F_H=99.7791\%,\qquad F_V=98.4837\%,\qquad
F_D=F_A=99.5134\%,\qquad F_R=F_L=99.3197\%.
\end{equation}
The diagonal contributions are the same for the four balanced
superpositions. Their fidelities differ because the term in
\(\Gamma\) proportional to \(a^*b\) contributes with opposite
signs for linear and circular superpositions. The equality within pairs
\(D,A\) and \(R,L\) is preserved. At \(\eta=0.50\),
the corresponding fidelities are approximately
\(99.27\%\), \(95.17\%\), \(98.43\%\), and \(97.80\%\).

Figure~\ref{fig:fig_4}(b) resolves the diagonal contributions for
the two basis inputs. The intended contribution remains dominant.
The false-positive probabilities obey
\[
P_{\mathrm{fp}}^{(\pm)}(a,b)
=|a|^2P_{\mathrm{fp}}^{(\pm)}(1,0)
+|b|^2P_{\mathrm{fp}}^{(\pm)}(0,1).
\]
For \(H\), the target is the even cat, and the unwanted population
is \(\eta_A^2P_{\mathrm{sep}}^{(H)}+P_{\mathrm{fp}}^{(-)}(1,0)\).
For \(V\), the target is the odd cat, and the unwanted population
is \(\eta_A^2P_{\mathrm{sep}}^{(V)}+P_{\mathrm{fp}}^{(+)}(0,1)\).
The latter contains the larger even-cat contribution from an
\(HV\) pair in \(A\), including the records obtained when the input
photon is lost. This explains the lower fidelity for \(V\).

At \(\eta=0.85\), Table~\ref{tab:DVtoCV_polBSM_fp} gives the
normalized false-positive populations and the conditional fidelities.
The populations orthogonal to the two basis targets are
\(2.208537\times10^{-3}\) for \(H\) and
\(1.516277\times10^{-2}\) for \(V\), equal to \(1-F_H\) and \(1-F_V\), respectively. The retained probabilities per resource preparation
attempt are \(1.75265\times10^{-4}\) for \(H\),
\(1.76517\times10^{-4}\) for \(V\), and
\(1.75891\times10^{-4}\) for each balanced superposition.
Dividing by \(P_{\mathrm{herald}}\) gives approximately
\(2.70\%\)--\(2.72\%\) per ancillary herald.

\begin{table*}[t]
\centering
\caption{Polarization Bell-measurement false-positive contributions
and conditional teleportation fidelities at
\(\eta_{B'}=\eta_{C'}=\eta_A=0.85\).
All tabulated values are expressed as percentages.
The even and odd cat populations are normalized by the retained
probability \(P_{\Pi}(a,b)\) in Eq.~\eqref{eq:P_Phi_norm}.
The intended contribution is
\(\eta_A^2P_{\mathrm{succ}}^{(R)}(\eta)/2\).
The fidelity includes the coherence in
Eq.~\eqref{eq:DVtoCV_extra_coherence}.}
\vspace{0.5ex}
\begin{tabular}{lccc}
\hline\hline
Input state & \(P_{\mathrm{fp}}^{(+)}/P_{\Pi}\) (\%)
& \(P_{\mathrm{fp}}^{(-)}/P_{\Pi}\) (\%) & \(F\) (\%) \\
\hline
\(H\)   & \(1.185740\) & \(0.002618819\) & \(99.7791\) \\
\(V\)   & \(1.176762\) & \(0.5899628\)   & \(98.4837\) \\
\(D,A\) & \(1.181235\) & \(0.2973365\)   & \(99.5134\) \\
\(R,L\) & \(1.181235\) & \(0.2973365\)   & \(99.3197\) \\
\hline\hline
\end{tabular}
\label{tab:DVtoCV_polBSM_fp}
\end{table*}

The preparation herald is followed by a polarization BSM that
conditions the transfer to mode \(D\). For the assumed single
photon input, the retained two photon coincidences exclude
vacuum in \(A\), while leaving the CV output unmeasured.
Within the one photon subspace of each input, the analyzer
distinguishes \(\Phi^+\) and \(\Phi^-\), while the experiment
of Sychev \textit{et al.}~\cite{sychev_NatComm2018} retained
\(\Psi^-\) alone. For the balanced intended resource and ideal
detection, the two retained outcomes give a combined Bell
selection probability of \(1/2\). Photon number resolution
rejects detected excess photons, but loss allows some two
photon contributions in \(A\) to produce retained coincidences.
These include events in which the input photon is lost and
both photons of a pair \(HV\) in \(A\) are detected.
The conditional output therefore contains false-positive
contributions in addition to the imperfections inherited
from the one photon resource. Coherence in the resource and
between indistinguishable false-positive amplitudes contributes
to the output coherence and accounts for the distinct
fidelities of the \(D,A\) and \(R,L\) inputs for the specified
source phases. The conditional output state determines the
fidelity of teleportation, while
\(P_{\Pi}(a,b)/P_{\mathrm{herald}}\) gives the probability of a
retained coincidence per ancillary herald, including
false-positive events.

\section{CV$\boldsymbol{\to}$DV teleportation}
\label{sec:CVtoDV}

\begin{figure*}[t]
  \centering
  \includegraphics[width=0.5\linewidth]{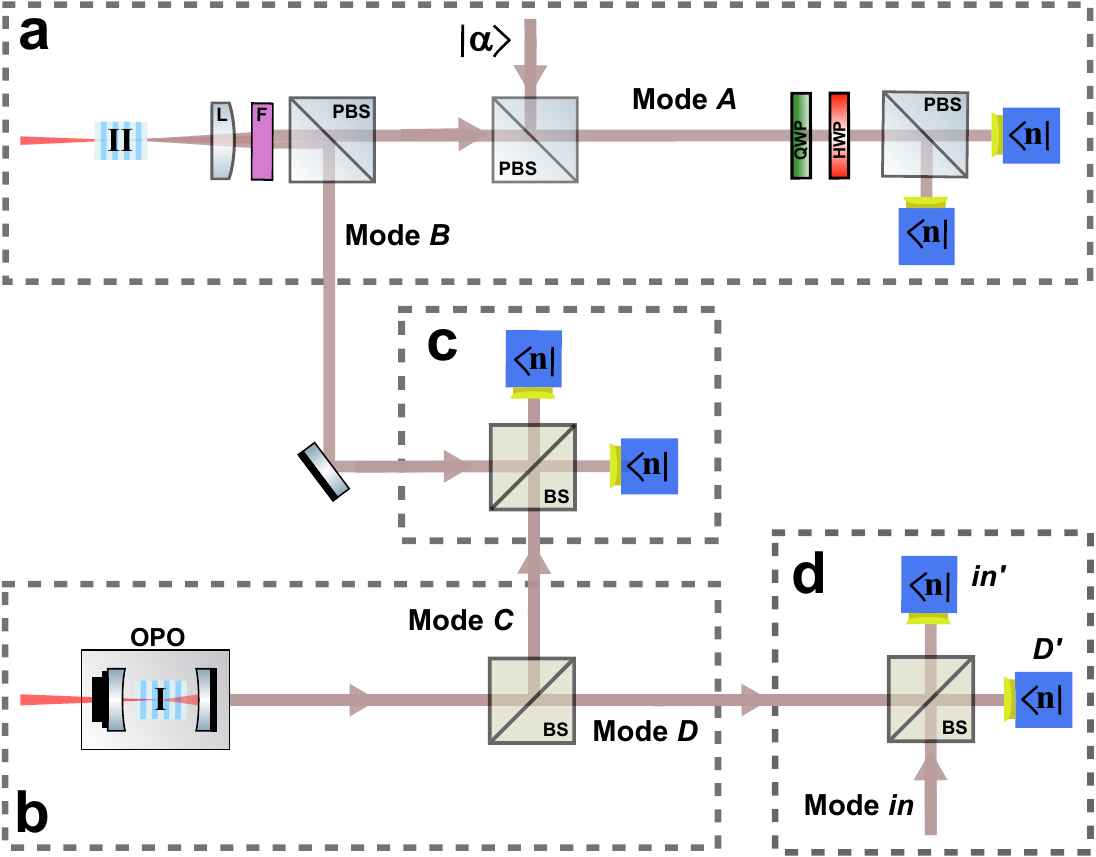}
  \caption{Conceptual scheme of the CV$\!\to$DV teleporter. (a--c) Heralded preparation of the hybrid resource, whose intended one photon contribution is \(\ket R_{AD}\). (d) Parity-resolved BSM for CV$\!\to$DV teleportation: the unknown input mode \(\mathit{in}\) interferes with resource mode \(D\) on a balanced BS, and PNRDs on \((\mathit{in}',D')\) implement the vacuum, nonvacuum even, and odd projectors that define the teleportation outcome. The reported CV$\!\to$DV results are postselected on exactly one photon in the DV output mode \(A\).}
\label{fig:fig_5}
\end{figure*}

Figure~\ref{fig:fig_5} summarizes the CV$\!\to$DV teleportation protocol. The intended one photon contribution \(\ket{R}_{AD}\) to the hybrid resource is prepared as described in Sec.~\ref{sec:resource_prep}, while the unknown CV input is expressed in the cat basis as
\begin{equation}
\ket{\psi_{\mathit{in}}}
=
a\,\ket{\mathrm{cat}_{+}}_{\mathit{in}}
+
b\,\ket{\mathrm{cat}_{-}}_{\mathit{in}},
\qquad
|a|^{2}+|b|^{2}=1 .
\label{eq:CVtoDV_input_main}
\end{equation}
Such states can be approximated, for example, by displacement-assisted photon subtraction from a single-mode squeezed vacuum~\cite{TakeokaSasaki2007}. Throughout this section, the input labels \(H,V,D,A,R,L\) refer to the corresponding target polarization states \(a\ket H+b\ket V\); the physical input is the CV state in Eq.~\eqref{eq:CVtoDV_input_main}. The amplitude \(\alpha\) is that of the transmitted resource mode \(D\), as defined in Sec.~\ref{sec:resource_prep}.

\subsection{Ideal case}
\label{subsec:CVtoDV-ideal}

CV BSM mixes modes \((\mathit{in},D)\) in a balanced BS,
\begin{equation}
U_{\mathrm{BS}}^{(\mathit{in}{:}D)}
\ket{\beta}_{\mathit{in}}\ket{\gamma}_{D}
=
\ket{\tfrac{\beta+\gamma}{\sqrt2}}_{\mathit{in}'}
\ket{\tfrac{\beta-\gamma}{\sqrt2}}_{D'}.
\label{eq:CVtoDV_BS_main}
\end{equation}
The two CV modes have equal encoding amplitudes and a common optical phase,
$ \alpha_{\mathit{in}} = \alpha_D \equiv \alpha $,
so that the balanced BS maps each coherent product to one bright output and one dark output.
Specifically, taking \(\beta,\gamma\in\{\pm\alpha\}\) yields
\begin{align}
\ket{\pm\alpha}_{\mathit{in}}\ket{\pm\alpha}_{D}
&\mapsto
\ket{\pm\sqrt2\,\alpha}_{\mathit{in}'}\ket{0}_{D'},
\label{eq:CVtoDV_same_sign_main}
\\
\ket{\pm\alpha}_{\mathit{in}}\ket{\mp\alpha}_{D}
&\mapsto
\ket{0}_{\mathit{in}'}\ket{\pm\sqrt2\,\alpha}_{D'}.
\label{eq:CVtoDV_opposite_sign_main}
\end{align}
Accordingly, the coherent-state Bell combinations are mapped as
\begin{align}
\ket{\alpha}_{\mathit{in}}\ket{\alpha}_{D}
\pm
\ket{-\alpha}_{\mathit{in}}\ket{-\alpha}_{D}
&\mapsto
\left(
\ket{\sqrt2\,\alpha}_{\mathit{in}'}
\pm
\ket{-\sqrt2\,\alpha}_{\mathit{in}'}
\right)\ket{0}_{D'},
\label{eq:CVtoDV_Bell_same_main}
\\
\ket{\alpha}_{\mathit{in}}\ket{-\alpha}_{D}
\pm
\ket{-\alpha}_{\mathit{in}}\ket{\alpha}_{D}
&\mapsto
\ket{0}_{\mathit{in}'}
\left(
\ket{\sqrt2\,\alpha}_{D'}
\pm
\ket{-\sqrt2\,\alpha}_{D'}
\right).
\label{eq:CVtoDV_Bell_opposite_main}
\end{align}
The CV BSM is therefore realized by resolving each output mode into vacuum, nonvacuum even parity, and odd parity,
\begin{equation}
M_{ij}
=
\Pi_{i}^{(\mathit{in}')}\!\otimes\!\Pi_{j}^{(D')},
\qquad
i,j\in\{\mathrm{vac},\mathrm{e},\mathrm{o}\},
\label{eq:telep_Mij_main}
\end{equation}
with
\begin{equation}
\Pi_{\mathrm{vac}}=\ket{0}\!\bra{0},\qquad
\Pi_{\mathrm{e}}=\sum_{n=1}^{\infty}\ket{2n}\!\bra{2n},\qquad
\Pi_{\mathrm{o}}=\sum_{n=0}^{\infty}\ket{2n+1}\!\bra{2n+1}.
\label{eq:CVtoDV_projectors_main}
\end{equation}
Note that the even projector excludes the vacuum component, allowing one to distinguish between the bright and dark ports. As shown explicitly in Appendix~\ref{app:CV-DV-BS}, this measurement structure implies that only the five records exist:
\begin{equation}
(\mathrm{o},\mathrm{vac}),\quad
(\mathrm{vac},\mathrm{o}),\quad
(\mathrm{e},\mathrm{vac}),\quad
(\mathrm{vac},\mathrm{e}),\quad
(\mathrm{vac},\mathrm{vac}) .
\label{eq:CVtoDV_allowed_records_main}
\end{equation}

The input of the interferometer is
\begin{equation}
\ket{\Omega}_{\mathit{in},AD}
=
\ket{\psi_{\mathit{in}}}_{\mathit{in}}\otimes \ket{R}_{AD},
\label{eq:telep_joint_pure_cv2dv}
\end{equation}
where \(\ket{R}_{AD}\) is the hybrid resource state of Eq.~\eqref{eq:idealR} with balanced coefficients:
\begin{equation}
\ket{R}_{AD}
=
c_H\ket{H}_{A}\ket{\mathrm{cat}_{+}}_{D}
+
c_V\ket{V}_{A}\ket{\mathrm{cat}_{-}}_{D},
\qquad c_H = c_V = 1/\sqrt{2} .
\label{eq:CVtoDV_resource_main}
\end{equation}
In the operator expressions below, the BS, projectors, and loss channels act in the indicated CV modes; their identity action in mode \(A\) is implicit. After the CV BSM, the unnormalized conditional state is
\begin{equation}
\tilde{\rho}_{ij}
=
M_{ij}
U_{\mathrm{BS}}^{(\mathit{in}{:}D)}
\left(
\ket{\psi_{\mathit{in}}}\!\bra{\psi_{\mathit{in}}}
\otimes
\ket{R}\!\bra{R}_{AD}
\right)
U_{\mathrm{BS}}^{(\mathit{in}{:}D)\dagger}
M_{ij}.
\label{eq:telep_instrument_unnorm_main}
\end{equation}
The probability of the outcome $ (i, j) $ and the normalized output state are written as
\begin{equation}
P_{ij}=\Tr[\tilde{\rho}_{ij}],
\qquad
\rho^{\mathrm{DV}}_{ij}
=
\frac{\Tr_{\mathit{in}',D'}[\tilde{\rho}_{ij}]}{P_{ij}}.
\label{eq:telep_instrument_main}
\end{equation}

The four retained outcomes project mode \(A\) as
\begin{align}
(\mathrm{o},\mathrm{vac}):\quad
& \ket{\psi_{\mathrm{o},\mathrm{vac}}}
\propto
b N_{+}N_{-}\ket{H}_{A}
+
a N_{+}N_{-}\ket{V}_{A},
\nonumber \\
(\mathrm{vac},\mathrm{o}):\quad
& \ket{\psi_{\mathrm{vac},\mathrm{o}}}
\propto
b N_{+}N_{-}\ket{H}_{A}
-
a N_{+}N_{-}\ket{V}_{A},
\nonumber \\
(\mathrm{e},\mathrm{vac}):\quad
& \ket{\psi_{\mathrm{e},\mathrm{vac}}}
\propto
a N_{+}^{2}\ket{H}_{A}
+
b N_{-}^{2}\ket{V}_{A},
\nonumber \\
(\mathrm{vac},\mathrm{e}):\quad
& \ket{\psi_{\mathrm{vac},\mathrm{e}}}
\propto
a N_{+}^{2}\ket{H}_{A}
-
b N_{-}^{2}\ket{V}_{A}.
\label{eq:telep_map_vac_e}
\end{align}
The remaining record \((\mathrm{vac},\mathrm{vac})\) is not conclusive and is discarded since the corresponding conditional state contains only the component \(\ket{H}\). Appendix~\ref{app:CV-DV-output} shows that the double-vacuum projection receives a contribution only from the even-cat components of both the input and the resource.
The retained outcomes are therefore
\begin{equation}
\mathcal{S}
=
\{(\mathrm{o},\mathrm{vac}),\,
(\mathrm{vac},\mathrm{o}),\,
(\mathrm{vac},\mathrm{e}),\,
(\mathrm{e},\mathrm{vac})\}.
\label{eq:CVtoDV_success_set_main}
\end{equation}

The corresponding Pauli corrections in mode \(A\) are
\begin{equation}
\label{eq:telep_ff_fid_full}
U_{\mathrm{o},\mathrm{vac}}=X_{A},\quad
U_{\mathrm{vac},\mathrm{o}}=Z_{A}X_{A},\quad
U_{\mathrm{vac},\mathrm{e}}=Z_{A},\quad
U_{\mathrm{e},\mathrm{vac}}=\openone_{A}.
\end{equation}
For the outcomes \( (\mathrm{o},\mathrm{vac}) \) and \( (\mathrm{vac},\mathrm{o}) \), the output states, after the corresponding feedforward correction, reproduce the target state \( \ket{\psi_{\mathrm{tar}}}=a\ket{H}+b\ket{V} \) exactly. However, for outcomes \( (\mathrm{vac},\mathrm{e}) \) and \( (\mathrm{e},\mathrm{vac}) \), the corrected output states generally differ from the target at finite \(\alpha\), due to the unequal normalization factors \(N_{+}\) and \(N_{-}\) of the even and odd cat states, with \(N_{+}<N_{-}\). This asymmetry is a direct consequence of the nonorthogonality of the coherent components and vanishes in the limit \(|\alpha|\gg 1\), where \(N_{+}\) and \(N_{-}\) become effectively equal. The fidelity of the output state conditioned on each outcome is then given by
\begin{equation}
F_{ij}
=
\bra{\psi_{\mathrm{tar}}}
U_{ij}\,\rho^{\mathrm{DV}}_{ij}\,U_{ij}^{\dagger}
\ket{\psi_{\mathrm{tar}}}.
\label{eq:CVtoDV_branch_fidelity_main}
\end{equation}

\begin{figure*}[t]
\centering
\begin{minipage}[t]{0.85\textwidth}
\begin{minipage}[t]{0.48\textwidth}
\centering
\begin{overpic}[width=\linewidth]{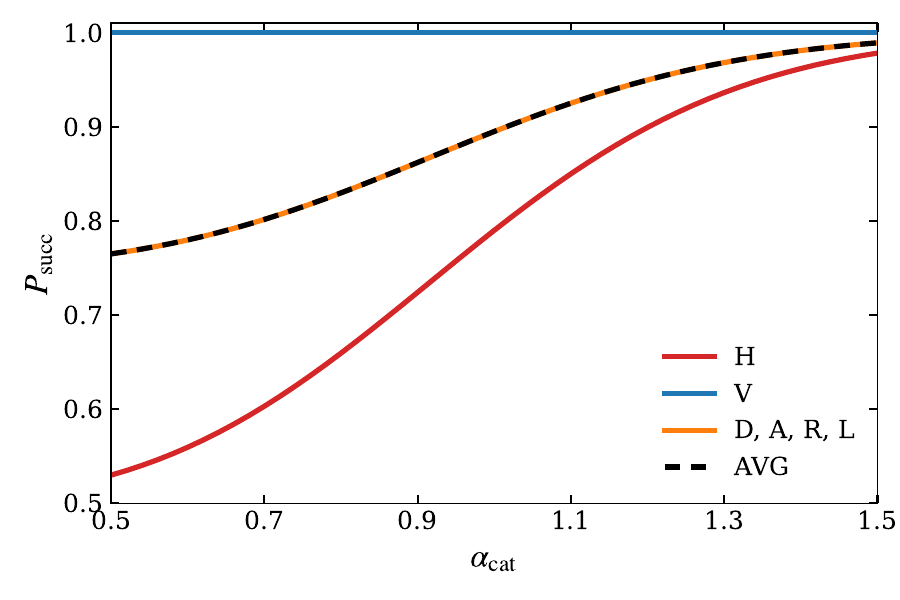}
  \put(-2.5,60){\bfseries (a)}
\end{overpic}
\end{minipage}\hfill
\begin{minipage}[t]{0.48\textwidth}
\centering
\begin{overpic}[width=\linewidth]{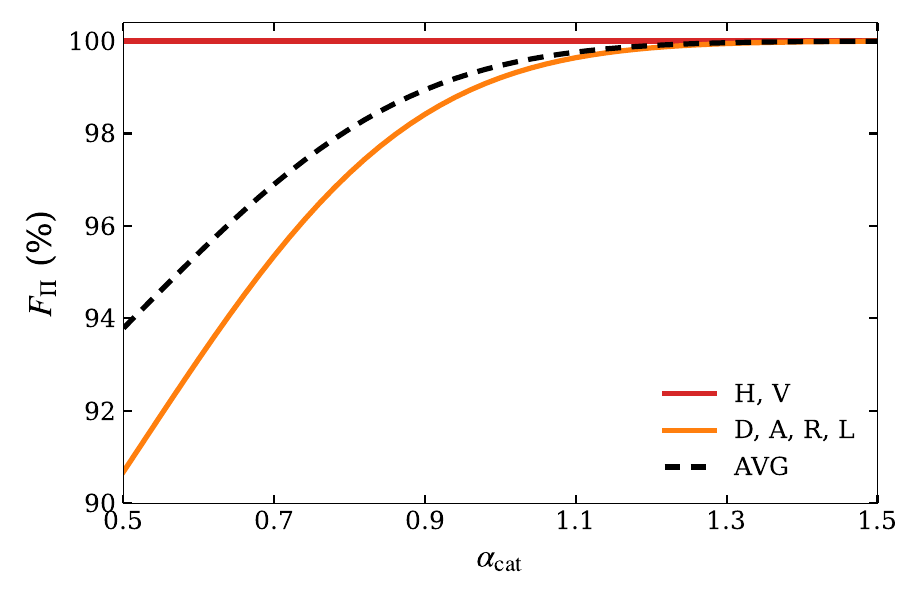}
  \put(-2.5,60){\bfseries (b)}
\end{overpic}
\end{minipage}
\end{minipage}\\[1.8ex]
\begin{overpic}[width=0.8\textwidth]{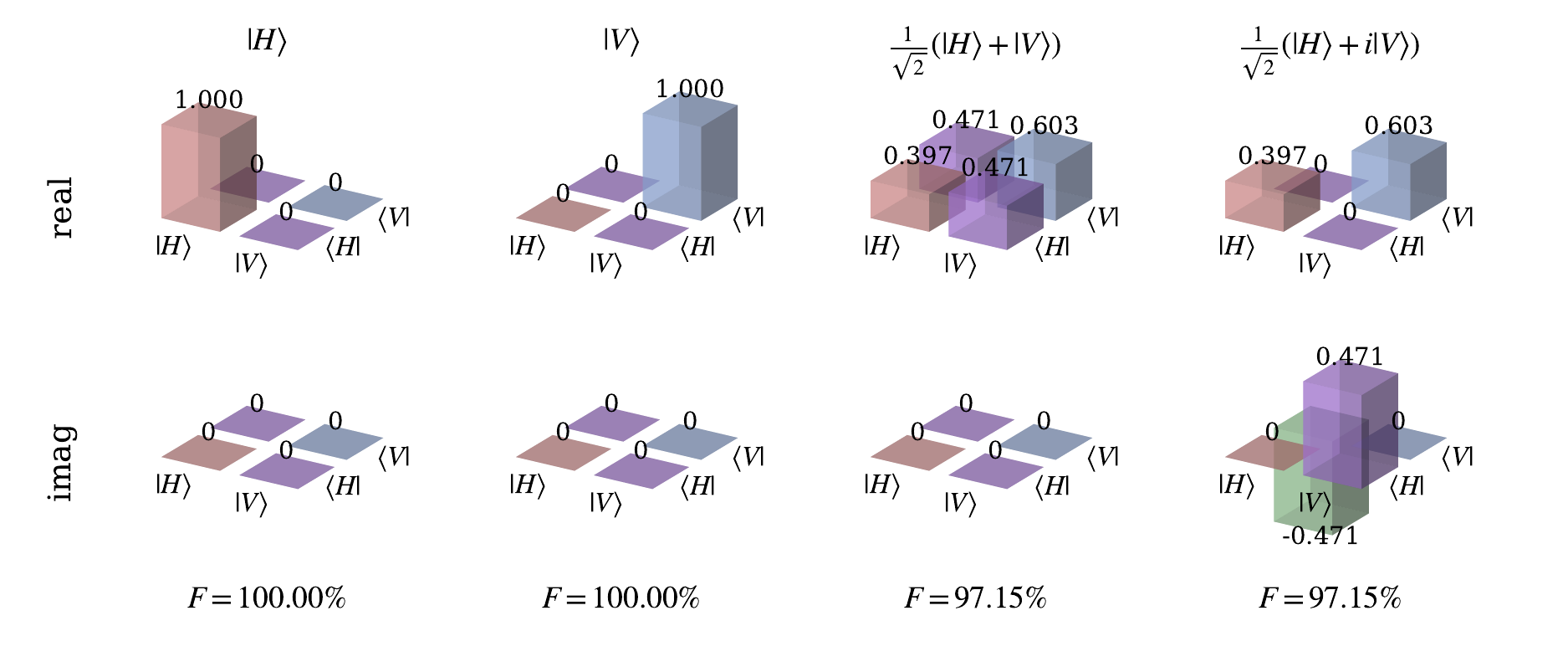}
  \put(-3.5,40){\bfseries (c)}
\end{overpic}

\caption{%
\textbf{(a)} The success probability \(P_{\mathrm{succ}}\) of the CV BSM,
with respect to the encoding amplitude \(\alpha_{\mathrm{cat}}^{(D)}=\alpha_{\mathrm{cat}}^{(\mathit{in})}\), using the ideal balanced resource and unit detector efficiencies.
\textbf{(b)} CV$\!\to$DV conditional overlap fidelity, in percent, versus the encoding amplitude. For each target \(\ket\Pi\), the plotted \(F_{\Pi}\) denotes \(F_{\mathrm{succ}}\).
\textbf{(c)} Real and imaginary matrix elements of the normalized DV output for the same ideal protocol at \(\alpha_{\mathrm{cat}}^{(D)}=\alpha_{\mathrm{cat}}^{(\mathit{in})} = 0.8\).
All results use the one photon resource. The curves labeled AVG give the arithmetic means over the six input states.
}
\label{fig:fig_6}
\end{figure*}

Appendix~\ref{app:CV-DV-prob} derives the probability of each outcome. For the normalized balanced resource with $ c_H = c_V $, these probabilities are
\begin{align}
P_{\mathrm{o},\mathrm{vac}}
=
P_{\mathrm{vac},\mathrm{o}}
&=
\frac{1}{4} ,
\nonumber
\\
P_{\mathrm{e},\mathrm{vac}}
=
P_{\mathrm{vac},\mathrm{e}}
&=
\frac{1}{4}\left[|a|^{2}\left(\frac{1-e^{-2|\alpha|^{2}}}{1+e^{-2|\alpha|^{2}}}\right)^{2}+|b|^{2}\right], 
\nonumber
\\
P_{\mathrm{vac},\mathrm{vac}}
&=
\frac{2e^{-2|\alpha|^{2}}}{\bigl(1+e^{-2|\alpha|^{2}}\bigr)^{2}} |a|^{2}.
\label{eq:CVtoDV_prob}
\end{align}
The outcomes $(\mathrm{o},\mathrm{vac})$ and $(\mathrm{vac},\mathrm{o})$ retain the probability $ \frac{1}{4} $ of a conventional BSM, while for the outcomes $(\mathrm{e},\mathrm{vac})$ and $(\mathrm{vac},\mathrm{e})$, the vacuum contribution is assigned to the discarded outcome $(\mathrm{vac},\mathrm{vac})$. That is because, in CV BSM, the outcome $(\mathrm{vac},\mathrm{vac})$ does not allow one to identify which mode corresponds to the bright port after the BS interference, leading to an inherent ambiguity. The total success probability can be written as
\begin{equation}
P_{\mathrm{succ}}^{\mathrm{CV}\to\mathrm{DV}}
=
1-P_{\mathrm{vac},\mathrm{vac}}
=
1 - \frac{2e^{-2|\alpha|^{2}}}{\bigl(1+e^{-2|\alpha|^{2}}\bigr)^{2}} |a|^{2}.
\label{eq:CVtoDV_Psucc_main}
\end{equation}
These probabilities are conditioned on the ideal one photon resource \(\ket R_{AD}\). At finite encoding amplitude, the total success probability, shown in Fig.~\ref{fig:fig_6}(a), achieves unity only when the target state contains only the $ \ket{V} $ component. In other cases, it generally increases with the encoding amplitude. These trends follow directly from the parity-resolving nature of CV BSM: increasing \(\alpha_{\mathrm{cat}}\) suppresses the vacuum contribution associated with the even cat component and thereby reduces the probability of the outcome \((\mathrm{vac},\mathrm{vac})\), while simultaneously improving the effective balance between the even and odd contributions in the conditioned state.

Finally, the conditional fidelity averaged over the retained outcomes is given by
\begin{equation}
F_{\mathrm{succ}}
=
\frac{1}{P_{\mathrm{succ}}^{\mathrm{CV}\to\mathrm{DV}}}
\sum_{(i,j)\in\mathcal{S}} P_{ij}\,F_{ij}.
\label{eq:Fsucc_full}
\end{equation}
Figure~\ref{fig:fig_6}(b) shows the fidelity between the output state and the target state, averaged over the retained outcomes with their corresponding probabilities. Even with ideal detectors, the amplitude distortion in the nonvacuum even outcomes reduces the fidelity for superposition inputs. The four balanced superpositions $ \ket{D} $, $ \ket{A} $, $ \ket{R} $, and $ \ket{L} $ have the same ideal fidelity, so their curves coincide. The basis targets $ \ket{H} $ and $ \ket{V} $ retain unit fidelity.

These polarization dependent trends follow directly from the parity-resolved BSM and do not rely on any loss mechanism or resource imperfection. For \(\ket{H}\), postselection removes the double-vacuum outcome arising from the even-cat components; each retained outcome gives a pure DV output with unit fidelity after the Pauli correction. For \(\ket{V}\), the associated CV state \(\ket{\mathrm{cat}_{-}}\) does not have vacuum support, so all events are retained. For balanced superpositions, both even and odd components contribute, while the even nonvacuum outcomes change the relative amplitudes of the two logical components, leading to a reduction in fidelity. In the large-amplitude regime, both the fidelity and the success probability converge to unity, as expected.
Fig.~\ref{fig:fig_6}(c) visualizes the output states on the logical basis \(\{\ket{H},\ket{V}\}\), when $ \alpha_{\mathrm{cat}}^{(D)}=\alpha_{\mathrm{cat}}^{(\mathit{in})} = 0.8 $. For superposition inputs, the calculated coherence magnitude is slightly below the pure-state bound \(\sqrt{\rho_{HH}\rho_{VV}}\), because the retained even and odd outcomes give different normalized DV states. This branch structure is shown explicitly in Table~\ref{tab:appendix_ideal_outcomes}, Appendix~\ref{app:CV-DV-results}, where the outcome resolved probabilities and conditional overlaps are listed for each input state. The averaged ideal results discussed here are obtained by combining the four retained nonvacuum parity records, while discarding the $(\mathrm{vac},\mathrm{vac})$ outcome.

\subsection{CV loss and detector inefficiency}
\label{subsec:cv-loss-main}
All attenuation associated with this measurement step, including propagation loss after interference, coupling loss, and finite detector quantum efficiency, is modeled as quantum limited pure loss acting independently on the two output modes \((\mathit{in}',D')\),
\begin{equation}
\rho \ \mapsto\ 
\bigl(\mathcal{T}_{\eta_{\mathit{in}'}}\otimes \mathcal{T}_{\eta_{D'}}\bigr)
\!\left[
U_{\mathrm{BS}}^{(\mathit{in}{:}D)}\,\rho\,U_{\mathrm{BS}}^{(\mathit{in}{:}D)\dagger}
\right],
\label{eq:loss_after_BS}
\end{equation}
where \(\mathcal{T}_{\eta}\) denotes the quantum limited attenuator channel with transmissivity \(\eta\in(0,1]\). In the Fock basis, this channel takes the standard Kraus form
\begin{equation}
\mathcal{T}_{\eta}(\sigma)
=
\sum_{k=0}^{\infty}E_k(\eta)\,\sigma\,E_k^\dagger(\eta),
\qquad
E_k(\eta)
=
\sum_{n=k}^{\infty}
\sqrt{\binom{n}{k}}\,
(1-\eta)^{k/2}\eta^{(n-k)/2}\,
|n-k\rangle\langle n|.
\label{eq:pure_loss_kraus}
\end{equation}
When the transmissivities are symmetric, \(\eta_{\mathit{in}'}=\eta_{D'}\equiv\eta\), the loss channel commutes with the balanced BS, and therefore the measurement statistics remain unchanged regardless of whether the attenuation is applied before or after the BS. Under this symmetry assumption, propagation and coupling losses can therefore be incorporated into a common effective efficiency acting before the parity projectors in \((\mathit{in}',D')\).
Under \(\mathcal{T}_{\eta}\), the amplitude of a coherent state is reduced as
\begin{equation}
\ket{\alpha}\ \mapsto\ \ket{\sqrt{\eta}\,\alpha}.
\label{eq:coherent_loss_main}
\end{equation}
Accordingly, loss decreases the effective bright port amplitude in the CV BSM and attenuates the coherence between opposite coherent components. The attenuation and finite detector efficiency enter through this loss map only once. Dark counts and imperfect mode overlap are not included.

Let \(\rho_{\mathit{in}}\) denote the unknown CV input state in mode \(\mathit{in}\), and let \(\rho_{AD}\) be the normalized one photon resource of Eq.~\eqref{eq:rho_mixed_main}, including its retained coherence. In the ideal resource limit, one sets \(\rho_{AD}=\ket{R}\!\bra{R}_{AD}\). Since the CV BSM acts only on \((\mathit{in},D)\), using this resource is equivalent to conditioning on the ancillary herald and postselecting exactly one photon in the DV output mode \(A\). Neither the ancillary herald nor a retained CV Bell record alone imposes this condition. After interference and the two-port loss map, the joint state on \(\mathit{in}'\otimes A\otimes D'\) is
\begin{equation}
\rho_{\mathrm{att}}
=
\left(\mathcal{T}_{\eta_{\mathit{in}'}}\otimes \mathcal{T}_{\eta_{D'}}\right)
\!\left[
U_{\mathrm{BS}}^{(\mathit{in}{:}D)}
\left(\rho_{\mathit{in}}\otimes\rho_{AD}\right)
U_{\mathrm{BS}}^{(\mathit{in}{:}D)\dagger}
\right].
\label{eq:rho_after_loss_main}
\end{equation}
The CV BSM retains the outcomes
$ (i,j) \in \mathcal{S} = \{(\mathrm{o},\mathrm{vac}),\,(\mathrm{vac},\mathrm{o}),\,(\mathrm{e},\mathrm{vac}),\,(\mathrm{vac},\mathrm{e})\} $.
The probability and the associated conditional state are then
\begin{equation}
P_{ij}(\eta)
=
\Tr\!\left[M_{ij}\rho_{\mathrm{att}}M_{ij}\right],
\qquad
\rho^{\mathrm{DV}}_{ij}(\eta)
=
\frac{\Tr_{\mathit{in}',D'}\!\left[M_{ij}\rho_{\mathrm{att}}M_{ij}\right]}
{P_{ij}(\eta)}.
\label{eq:branch_defs_twoeta}
\end{equation}
The teleported DV state is obtained by applying the same feedforward unitaries \(U_{ij}\) as in Eq.~\eqref{eq:telep_ff_fid_full}.

The total success probability in the lossy case is the sum of the probabilities of the retained outcomes,
\begin{equation}
P_{\mathrm{succ}}^{\mathrm{CV}\to\mathrm{DV}}(\eta)
=
\sum_{(i,j)\in\mathcal{S}} P_{ij}(\eta),
\label{eq:cvloss_psucc_general}
\end{equation}
and the average fidelity is given by
\begin{equation}
F_{\mathrm{succ}}
=
\frac{1}{P_{\mathrm{succ}}^{\mathrm{CV}\to\mathrm{DV}}(\eta)}
\sum_{(i,j)\in\mathcal{S}} P_{ij}(\eta) 
\bra{\psi_{\mathrm{tar}}}
U_{ij}\,\rho^{\mathrm{DV}}_{ij}(\eta)\,U_{ij}^{\dagger}
\ket{\psi_{\mathrm{tar}}}.
\label{eq:cvloss_Fsucc}
\end{equation}
This form is the direct lossy generalization of the ideal parity-BSM protocol: loss modifies the measurement statistics through the attenuated CV state, and hence changes both the probability of each outcome and the corresponding output fidelity.

Thus, \(P_{\mathrm{succ}}^{\mathrm{CV}\to\mathrm{DV}}\) is the probability of a retained CV Bell record conditioned on the ancillary herald and \(n_A=1\). With \(\eta_h=P_1/P_{\mathrm{herald}}\) defined in Sec.~\ref{sec:resource_prep}, the corresponding joint probabilities are
\[
\begin{aligned}
\Pr(\mathcal S,n_A=1\mid\mathrm{herald})
&=\eta_h P_{\mathrm{succ}}^{\mathrm{CV}\to\mathrm{DV}},\\
\Pr(\mathrm{herald},\mathcal S,n_A=1)
&=P_1 P_{\mathrm{succ}}^{\mathrm{CV}\to\mathrm{DV}}.
\end{aligned}
\]
The second expression is per resource preparation attempt, assuming the specified input states are available. A retained CV Bell record can also occur when \(A\) is vacuum and no polarization qubit is supplied. This contribution acts as an erasure and is excluded by the output postselection; it is distinct from the discarded \((\mathrm{vac},\mathrm{vac})\) record of the CV BSM. Vacuum in \(A\) therefore reduces the probability of obtaining a teleported qubit without changing its fidelity after exact one photon postselection.

\subsection{Analysis}

\begin{figure*}[t]
\centering
\begin{minipage}[t]{0.85\textwidth}
\begin{minipage}[t]{0.48\textwidth}
\centering
\begin{overpic}[width=\linewidth]{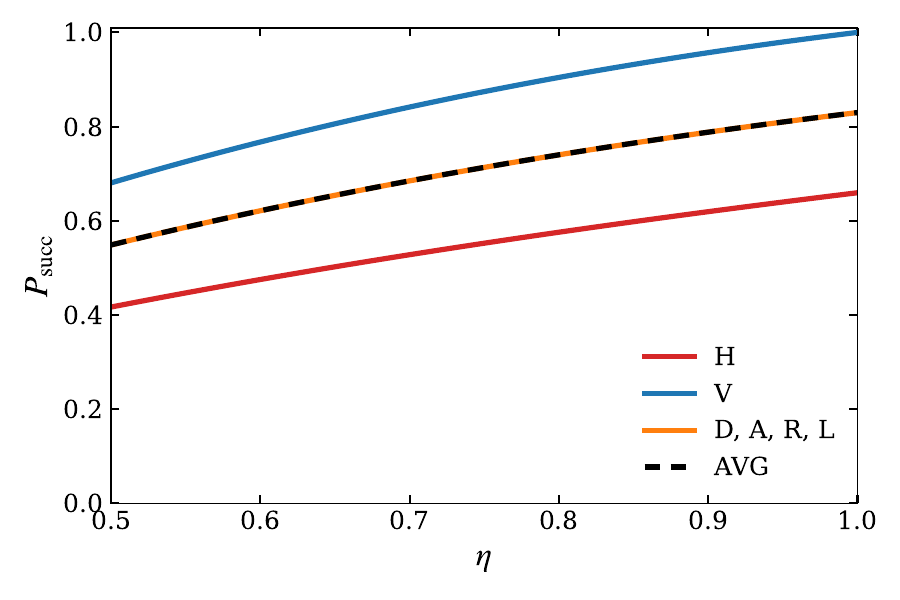}
  \put(-2.5,60){\bfseries (a)}
\end{overpic}
\end{minipage}\hfill
\begin{minipage}[t]{0.48\textwidth}
\centering
\begin{overpic}[width=\linewidth]{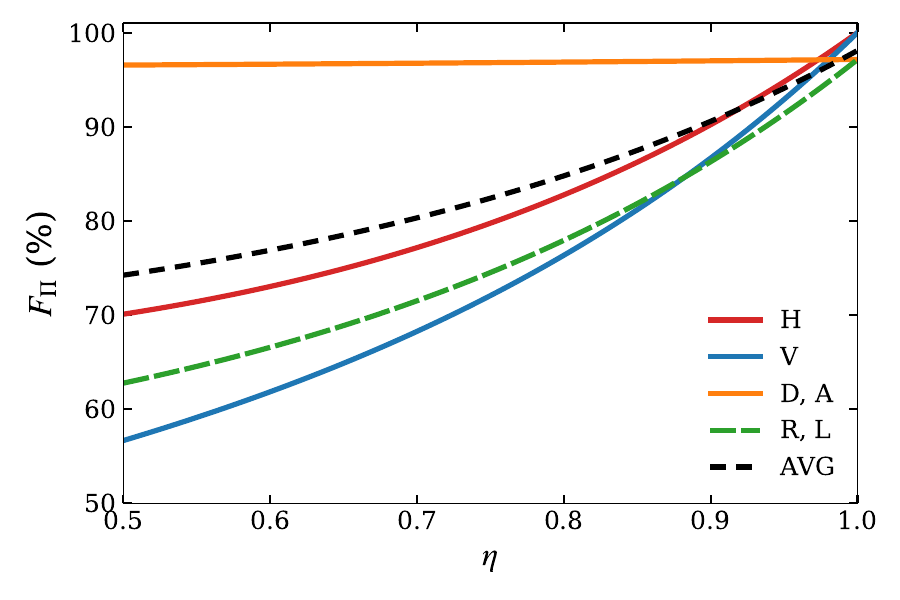}
  \put(-2.5,60){\bfseries (b)}
\end{overpic}
\end{minipage}
\end{minipage}\\[1.0ex]
\begin{overpic}[width=0.8\textwidth]{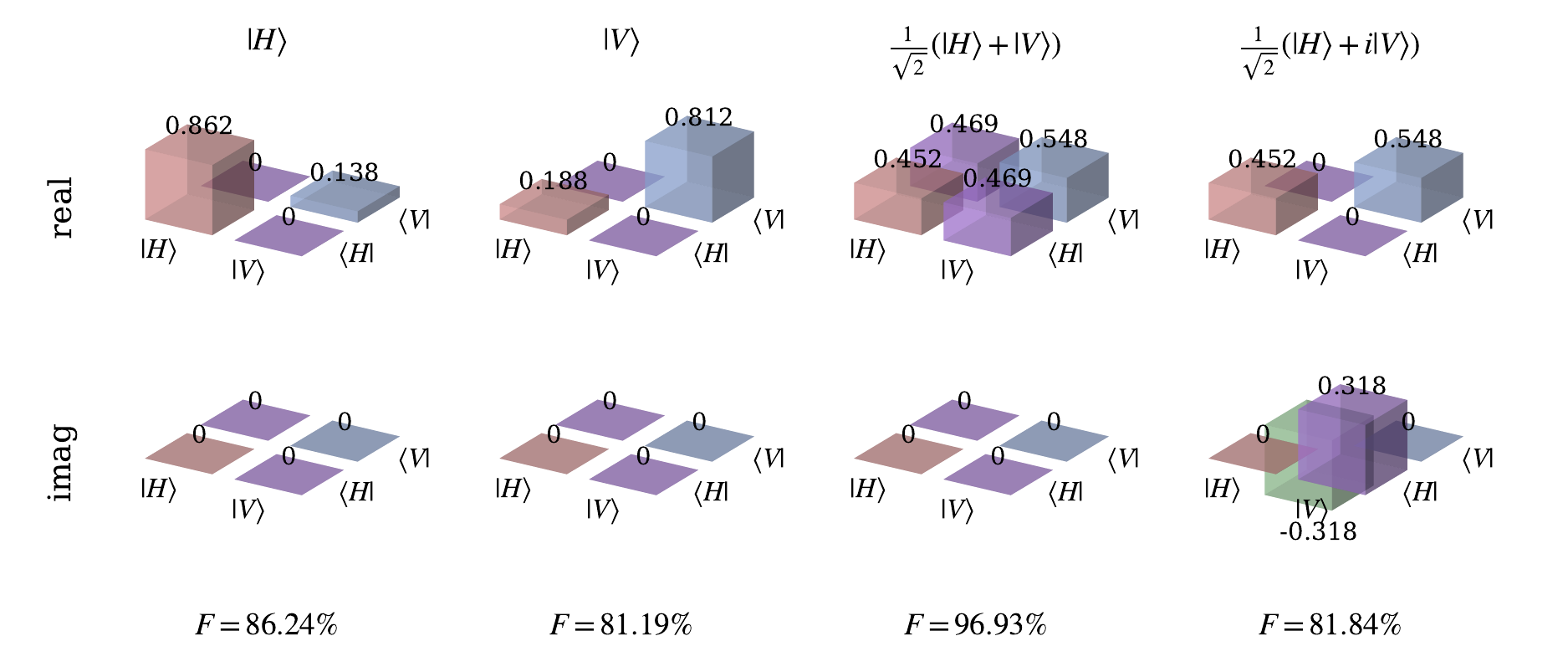}
  \put(-3.5,40){\bfseries (c)}
\end{overpic}

\caption{%
\textbf{(a)} The success probability \(P_{\mathrm{succ}}\) of the CV BSM for different target states, 
as functions of the common detector efficiency \(\eta\), 
at the fixed encoding amplitude \(\alpha_{\mathrm{cat}}^{(D)}=\alpha_{\mathrm{cat}}^{(\mathit{in})}=0.8\) .
\textbf{(b)} CV$\!\to$DV conditional overlap fidelities, in percent, under the same conditions; \(F_{\Pi}\) denotes \(F_{\mathrm{succ}}\) for target \(\ket\Pi\).
\textbf{(c)} Real and imaginary matrix elements of the normalized DV output, for the target states indicated at the top of each panel, at \(\eta=0.85\).
The probabilities and fidelities are conditioned on the ancillary herald and exactly one photon in \(A\). Output photon number selection is ideal; the common \(\eta\) applies to the resource herald and CV BSM detectors. The success probability per ancillary herald is \(\eta_h P_{\mathrm{succ}}\). AVG denotes the arithmetic mean over the six input states.
}
\label{fig:fig_7}
\end{figure*}

The loss analysis uses a common efficiency for resource heralding and the CV BSM,
$ \eta_{B'}=\eta_{C'}=\eta_{D'}=\eta_{\mathit{in}'}\equiv\eta $,
while keeping the cat amplitude fixed at \(\alpha_{\mathrm{cat}}^{(D)}=\alpha_{\mathrm{cat}}^{(\mathit{in})}=0.8\). The source parameters and truncation are those of Sec.~\ref{sec:resource_prep} and Appendix~\ref{app:source_orders}. The common efficiency does not include an output detector in \(A\), where exact one photon postselection is assumed.
In this setting, decreasing \(\eta\) affects the protocol in two coupled ways: it modifies the composition of the one photon resource through the PNRD model of Sec.~\ref{sec:imperfections_PNRD}, and alters the BSM statistics resolved by parity through the loss analysis of Sec.~\ref{subsec:cv-loss-main}. 

Figures~\ref{fig:fig_7}(a) and (b) show the efficiency dependence of the probability and the conditional fidelity of the retained events, respectively. The probability decreases monotonically for every input as \(\eta\) is reduced, because lower efficiency increases the probability of the discarded \((\mathrm{vac},\mathrm{vac})\) record in the CV BSM. The probability of success depends strongly on the input even in the ideal limit: \(P_{\mathrm{succ}}\) changes from \(0.6596\) for \(\ket{H}\) to \(1.0000\) for \(\ket{V}\), while the superposition inputs give the common value \(0.8298\). This asymmetry is intrinsic to the parity-selection rule rather than a loss effect. For \(\ket{H}\), the even projector excludes the vacuum contribution and therefore leaves a finite discarded \((\mathrm{vac},\mathrm{vac})\) branch even at \(\eta=1\), whereas for \(\ket{V}\) no such intrinsic discard occurs. As \(\eta\) is reduced to \(0.5\), the probability of success decreases to \(0.4168\) for \(\ket{H}\), \(0.6805\) for \(\ket{V}\), and \(0.5487\) for the superposition inputs.

The conditional fidelities of the basis target states $ \ket{H} $ and $ \ket{V} $ decrease from \(100\%\) to \(70.10\%\) for \(\ket H\) and from \(100\%\) to \(56.68\%\) for \(\ket V\) as \(\eta\) decreases from \(1\) to \(0.5\). In contrast, for the superpositions $ \ket{D} $ and $ \ket{A} $, the fidelity remains close to its value at $ \eta = 1 $, varying only from \(97.15\%\) at \(\eta=1\) to \(96.55\%\) at \(\eta=0.5\). The fidelity for the pair $ \ket{R} $ and $ \ket{L} $ is considerably more sensitive to efficiency, decreasing from \(97.15\%\) at \(\eta=1\) to \(62.77\%\) at \(\eta=0.5\).

For the balanced superposition states $ \{ \ket{D}, \ket{A} \} $ and $ \{ \ket{R}, \ket{L} \} $, the probability of success and fidelity exhibit qualitatively different behaviors. For this resource and the symmetric detector efficiencies, the probability of success remains the same for all balanced superposition states, because it depends on the populations $ |a|^2 $ and $ |b|^2 $, but not on their relative phase. In contrast, teleportation fidelity depends on the coherence between $ \ket{\alpha} $ and $ \ket{-\alpha} $, which is attenuated by loss. For a qualitative interpretation, consider the large-amplitude form of the resource state
$ \ket{R} \propto \ket{H}_A\ket{\mathrm{cat}_{+}}_D + \ket{V}_A\ket{\mathrm{cat}_{-}}_D
\approx \ket{D}_A\ket{\alpha}_D + \ket{A}_A\ket{-\alpha}_D $.
In this limit, the CV inputs associated with $ \ket{D} $ and $ \ket{A} $ approaches $ \ket{\alpha} $ and $ \ket{-\alpha} $, respectively, remain pure under attenuation. This helps explain their greater robustness, while the inputs associated with $ \ket{R} $ and $ \ket{L} $ require coherence between these coherent components and are more strongly affected by loss. At \(\alpha=0.8\), the calculation uses the exact cat normalizations and the complete one photon resource of Eq.~\eqref{eq:rho_mixed_main}. Its coherence between \(\ket H_A\ket{\mathrm{cat}_{-}}_D\) and \(\ket V_A\ket{\mathrm{cat}_{+}}_D\) gives a smaller additional change of opposite sign to the fidelities \(D,A\) and \(R,L\). Reducing \(\eta\) reduces the probability of retained outcomes for all inputs, while its effect on conditional DV output depends on the input coherence.

This behavior is shown in Fig.~\ref{fig:fig_7}(c), which shows the calculated DV-qubit density matrices of the lossy CV\(\to\)DV teleportation at the detector efficiency \(\eta=0.85\). For the target states \(\ket{H}\) and \(\ket{V}\), the calculated density matrices remain diagonal, as follows from the parity structure of the input and resource. Their finite reduction in fidelity originates from the loss driven redistribution among the retained parity branches together with the unwanted contributions already present in the one photon resource. The corresponding total success probabilities and conditional fidelities are \(P_{\mathrm{succ}}=0.5980\) and \(F=86.24\%\) for \(\ket{H}\), and \(P_{\mathrm{succ}}=0.9319\) and \(F=81.19\%\) for \(\ket{V}\).

For superposition inputs, by contrast, the relevant signature lies in the off-diagonal matrix elements. Although the fidelities for the target states $ \ket{D} $, $ \ket{A} $, $ \ket{R} $, and $ \ket{L} $ are identical in the ideal case [Fig.~\ref{fig:fig_6}(c)], they differ between the two pairs in the presence of loss. As loss degrades the coherence between $ \ket{\alpha} $ and $ \ket{-\alpha} $, the fidelity is comparatively robust for the target states $ \ket{D} $ and $ \ket{A} $, consistent with the high fidelity \(F_{D}=F_{A}=96.93\%\). For the target states $ \ket{R} $ and $ \ket{L} $, the off-diagonal elements are suppressed, leading to a pronounced reduction in fidelity to \(F_{R}=F_{L}=81.84\%\). Figure~\ref{fig:fig_7}(c) therefore shows that the separation between these input states is governed by the superposition structure of the calculated qubit state itself. Appendix~\ref{app:CV-DV-results}, through Table~\ref{tab:appendix_loss_outcomes}, makes explicit how finite efficiency increases the discarded vacuum contribution and alters the conditional overlaps for the retained parity records; the results reported here follow from combining those retained outcomes with their corresponding probabilities. All four balanced superpositions have \(P_{\mathrm{succ}}=0.7650\) at \(\eta=0.85\). With \(\eta_h=7.3867\%\), the success probabilities per ancillary herald are \(0.04417\), \(0.06884\), and \(0.05651\) for \(H\), \(V\), and the balanced superpositions, respectively.

In the CV$\!\to$DV direction, photon number resolution
distinguishes vacuum, nonvacuum even parity, and odd parity
records at the CV BSM outputs. Parity measurements have been
used for the teleportation between polarization and coherent-state
qubits~\cite{Park2012}; here, their performance is evaluated
with the resource prepared by the ancillary BSM.
For balanced intended resource and ideal detection,
odd records recover arbitrary logical amplitudes after the
corresponding Pauli correction. Nonvacuum even records instead
multiply the logical amplitudes by the unequal factors
\(N_+^2\) and \(N_-^2\). This nonunitary filtering at finite
cat amplitude originates in the Bell measurement and persists
despite the exact orthogonality of the cat basis and maximal
entanglement of the intended resource. The finite detector
efficiency modifies both the parity statistics and the
conditional output coherence.
A retained CV Bell record does not exclude vacuum in \(A\).
In the polarization encoding, this vacuum lies outside the
logical subspace and represents an erasure, whereas it is a
logical basis state in the single-rail encoding demonstrated
in ~\cite{Ulanov2017PRL}. The reported fidelity is
conditioned on exactly one photon in the DV output.
Under ideal output photon number selection,
\(\eta_hP_{\mathrm{succ}}^{\mathrm{CV}\to\mathrm{DV}}\)
is the joint probability of a retained CV Bell record and
a one photon polarization output per ancillary herald.
The resource vacuum therefore reduces the probability of obtaining the teleported qubit without degrading the fidelity of the postselected output state.

\section{Conclusion}
\label{sec:conclusion}

The resource BSM prepares polarization--cat entanglement by coherently
combining the single photon contributions from the DV and CV sources.
Photon number resolution makes this preparation selective: detected
multiphoton events that are compatible with a threshold click are
excluded from the herald. This reduces unwanted polarization--parity
correlations and improves the fidelity of the one photon resource to
the intended entangled state. For balanced sources and ideal ancillary
detection, the one photon component is the target maximally entangled
state. Finite efficiency admits emissions with undetected excess
photons; their populations and surviving coherence determine the
residual preparation imperfections.
The vacuum in the DV mode remains compatible with the herald and limits
the DV heralding efficiency even in the absence of detector loss.

This preparation benefits DV$\!\to$CV teleportation through the
suppression of unwanted resource contributions. The subsequent
polarization BSM also rejects the vacuum in \(A\) while leaving the CV
output unmeasured. With ideal detection at both stages, an arbitrary
polarization qubit is transferred to the cat basis with unit
conditional fidelity. At finite efficiency, the calculation includes
both unwanted resource contributions and false-positive coincidences
on the polarization analyzer. The source vacuum reduces the transfer
probability without reducing the conditional output fidelity.

In CV$\!\to$DV teleportation, the improved resource is subject to a
further limitation of the parity BSM. The polarization output requires
one photon postselection. For an ideal balanced resource and unit
detection efficiency, odd outcomes recover the target qubit exactly,
whereas nonvacuum even outcomes distort its relative amplitudes at
finite cat amplitude. This distortion for even outcomes is a property
of parity measurement and persists even for ideal resource
preparation. The resource BSM suppresses multiphoton false heralds
before either teleportation measurement; the derived conditional
states and success probabilities determine how this suppression
benefits state transfer and quantify the event rate permitted by
the source and detection efficiencies.

\begin{acknowledgments}
This work was supported by the National Research Foundation of Korea (RS-2024-00509800), National Research Council of Science and Technology (GTL25011-000), and the KIST institutional program (26E0001).

\end{acknowledgments}

\section*{Conflicts of Interest}

The authors declare no conflicts of interest.

\appendix

\section{Resource state under finite detector efficiency}
\label{app:source_orders}

\subsection{State preparation and ideal contribution}

The four-mode input is
\(\ket\Xi_{ABCD}=\ket\Psi_{AB}\otimes\ket\Phi_{CD}\).
The source expansion retains \(n_A\leq2\) and \(n_B+n_C\leq2\).
All amplitudes are obtained from normalized input sources before
this restriction; the truncated expansion is not renormalized.

The relative amplitudes of the DV source are
\begin{align}
\ket\Psi_{AB}\propto{}&
\ket0_A\ket0_B
+\gamma\ket H_A\ket1_B
+\alpha_{\mathrm{DV}}\ket V_A\ket0_B
\nonumber\\
&+\alpha_{\mathrm{DV}}\gamma\ket{HV}_A\ket1_B
+\gamma^2\ket{2_H}_A\ket2_B
+\frac{\alpha_{\mathrm{DV}}^2}{\sqrt2}\ket{2_V}_A\ket0_B
+\cdots.
\label{eq:app_DV}
\end{align}
Here \(\ket{HV}_A\equiv\ket{1_H1_V}_A\), and the Fock states
are normalized. For a single pair of SPDC modes, the normalized
pair source is
\(\sqrt{1-|\gamma|^2}\sum_{n=0}^{\infty}
\gamma^n\ket{n_H}_A\ket n_B\).
Its two-pair coefficient is \(\gamma^2\), since
\((\hat a_H^\dagger\hat b^\dagger)^2\ket{0,0}
=2\ket{2,2}\). The coherent seed instead has the coefficients
\(e^{-|\alpha_{\mathrm{DV}}|^2/2}
\alpha_{\mathrm{DV}}^n/\sqrt{n!}\).

For the CV source, the beam splitter transforms the input even cat
of amplitude \(\alpha/\sqrt{1-R}\) into
\begin{equation}
\begin{aligned}
\ket\Phi_{CD}
=N_+\!\left(\frac{\alpha}{\sqrt{1-R}}\right)
\Bigg[&\ket{\sqrt{\frac{R}{1-R}}\,\alpha}_C\ket\alpha_D
\\
&+\ket{-\sqrt{\frac{R}{1-R}}\,\alpha}_C\ket{-\alpha}_D\Bigg].
\end{aligned}
\label{eq:app_tapped_cat_exact}
\end{equation}
Expanding the coherent states in \(C\) gives the relative amplitudes
\begin{equation}
\ket\Phi_{CD}\propto
\ket{\mathrm{cat}_{+}}_D\ket0_C
+\kappa\ket{\mathrm{cat}_{-}}_D\ket1_C
+\frac{\kappa^2}{\sqrt2}
\left(\frac{N_-}{N_+}\right)^2
\ket{\mathrm{cat}_{+}}_D\ket2_C+\cdots,
\label{eq:app_CV}
\end{equation}
where \(N_\pm=N_\pm(\alpha)\) and \(\kappa\) is defined in
Eq.~\eqref{eq:kappa_def}. In particular,
\begin{equation}
\hat d\ket{\mathrm{cat}_{+}}
=\alpha\frac{N_+}{N_-}\ket{\mathrm{cat}_{-}},
\qquad
\hat d\ket{\mathrm{cat}_{-}}
=\alpha\frac{N_-}{N_+}\ket{\mathrm{cat}_{+}}.
\label{eq:app_cat_subtractions}
\end{equation}
Thus, two photon subtractions return even parity and satisfy
\(\hat d^2\ket{\mathrm{cat}_{+}}=\alpha^2\ket{\mathrm{cat}_{+}}\).
The two-photon coefficient in Eq.~\eqref{eq:app_CV} is therefore
\(R\alpha^2/[\sqrt2(1-R)]\).

The SPDC and CV source prefactors combine into the real positive
factor \(\mathcal N\), with
\begin{equation}
\mathcal N^2=(1-|\gamma|^2)
\frac{\cosh(|\alpha|^2)}{\cosh[|\alpha|^2/(1-R)]}.
\label{eq:source_normalization}
\end{equation}
The coherent-seed prefactor is written separately. The retained
four-mode state is
\begin{align}
\ket\Xi_{ABCD}\simeq{}&
\mathcal N e^{-|\alpha_{\mathrm{DV}}|^2/2}\Bigg[
\ket{0_A,0_B,0_C}\ket{\mathrm{cat}_{+}}_D
+\kappa\ket{0_A,0_B,1_C}\ket{\mathrm{cat}_{-}}_D
\nonumber\\
&+\frac{\kappa^2}{\sqrt2}\left(\frac{N_-}{N_+}\right)^2
\ket{0_A,0_B,2_C}\ket{\mathrm{cat}_{+}}_D
\nonumber\\
&+\gamma\ket{H_A,1_B,0_C}\ket{\mathrm{cat}_{+}}_D
+\gamma\kappa\ket{H_A,1_B,1_C}\ket{\mathrm{cat}_{-}}_D
\nonumber\\
&+\alpha_{\mathrm{DV}}\ket{V_A,0_B,0_C}\ket{\mathrm{cat}_{+}}_D
+\alpha_{\mathrm{DV}}\kappa\ket{V_A,0_B,1_C}\ket{\mathrm{cat}_{-}}_D
\nonumber\\
&+\frac{\alpha_{\mathrm{DV}}\kappa^2}{\sqrt2}
\left(\frac{N_-}{N_+}\right)^2
\ket{V_A,0_B,2_C}\ket{\mathrm{cat}_{+}}_D
+\gamma^2\ket{2_H{}_A,2_B,0_C}\ket{\mathrm{cat}_{+}}_D
\nonumber\\
&+\alpha_{\mathrm{DV}}\gamma\ket{HV_A,1_B,0_C}\ket{\mathrm{cat}_{+}}_D
+\alpha_{\mathrm{DV}}\gamma\kappa\ket{HV_A,1_B,1_C}\ket{\mathrm{cat}_{-}}_D
\nonumber\\
&+\frac{\alpha_{\mathrm{DV}}^2}{\sqrt2}\ket{2_V{}_A,0_B,0_C}\ket{\mathrm{cat}_{+}}_D
+\frac{\alpha_{\mathrm{DV}}^2\kappa}{\sqrt2}
\ket{2_V{}_A,0_B,1_C}\ket{\mathrm{cat}_{-}}_D
\nonumber\\
&+\frac{\alpha_{\mathrm{DV}}^2\kappa^2}{2}
\left(\frac{N_-}{N_+}\right)^2
\ket{2_V{}_A,0_B,2_C}\ket{\mathrm{cat}_{+}}_D
\Bigg].
\label{eq:Xi_truncated}
\end{align}

Retaining exactly one photon in \(A\) gives the joint incident
populations used in Section~\ref{sec:resource_prep}:
\begin{align}
P_{\mathit{in}}(1,0)
&=\mathcal N^2e^{-|\alpha_{\mathrm{DV}}|^2}|\gamma|^2,
\nonumber\\
P_{\mathit{in}}(0,1)
&=\mathcal N^2e^{-|\alpha_{\mathrm{DV}}|^2}
|\alpha_{\mathrm{DV}}\kappa|^2,
\nonumber\\
P_{\mathit{in}}(1,1)
&=\mathcal N^2e^{-|\alpha_{\mathrm{DV}}|^2}|\gamma\kappa|^2,
\nonumber\\
P_{\mathit{in}}(2,0)&=0,
\nonumber\\
P_{\mathit{in}}(0,2)
&=\frac{\mathcal N^2e^{-|\alpha_{\mathrm{DV}}|^2}}{2}
|\alpha_{\mathrm{DV}}|^2|\kappa|^4
\left(\frac{N_-}{N_+}\right)^4.
\label{eq:app_ancillary_population}
\end{align}
In particular, \(P_{\mathit{in}}(2,0)=0\) because two SPDC pairs
leave two photons in \(A\), outside the one photon restriction
used to define these populations. Their contribution to the
ancillary herald count is included in \(P_{2A}\) below.
Only \((n_B,n_C)=(1,0)\) and \((0,1)\) contribute to the intended
resource. The restriction on \(A\) defines its logical contribution;
it is not imposed by the ancillary heralding measurement.
Before that restriction, the leading terms for either ideal record are
\begin{equation}
\begin{aligned}
{}_{BC}\braket{\Psi^\pm|\Xi}_{ABCD}
\simeq\frac{\mathcal N e^{-|\alpha_{\mathrm{DV}}|^2/2}}{\sqrt2}
\Big[&\gamma\ket H_A\ket{\mathrm{cat}_{+}}_D
\pm\kappa\ket0_A\ket{\mathrm{cat}_{-}}_D
\\
&\pm\alpha_{\mathrm{DV}}\kappa\ket V_A\ket{\mathrm{cat}_{-}}_D
\Big],
\end{aligned}
\label{eq:full_herald_leading}
\end{equation}
with the terms containing two photons in \(A\) retained separately
in the total heralding probability below.

\subsection{Two-photon-induced imperfections}

For equal detector efficiencies and no dark counts, exactly one
of two ancillary photons is registered with probability
\begin{equation}
p_{2\to1}(\eta)=2\eta(1-\eta).
\label{eq:two_to}
\end{equation}
This total probability is independent of their distribution between
the two output ports. Within the one photon contribution in \(A\),
the retained inputs \((0,2)\) and \((1,1)\) populate
\(\rho_{\mathrm{sep}}^{(V)}\) and \(\rho_{\mathrm{sep}}^{(H)}\),
respectively. Their probabilities are
\begin{align}
P_{\mathrm{sep}}^{(V)}
&=p_{2\to1}(\eta)P_{\mathit{in}}(0,2)
=\mathcal N^2e^{-|\alpha_{\mathrm{DV}}|^2}
\eta(1-\eta)|\alpha_{\mathrm{DV}}|^2|\kappa|^4
\left(\frac{N_-}{N_+}\right)^4,
\nonumber\\
P_{\mathrm{sep}}^{(H)}
&=p_{2\to1}(\eta)P_{\mathit{in}}(1,1)
=2\mathcal N^2e^{-|\alpha_{\mathrm{DV}}|^2}
\eta(1-\eta)|\gamma\kappa|^2.
\label{eq:app_false_herald_probabilities}
\end{align}

Their coherence follows from the beam splitter transformations
\begin{align}
U_{BC}^{(1/2)}\ket{1,1}_{BC}
&=\frac{\ket{2,0}_{B'C'}-\ket{0,2}_{B'C'}}{\sqrt2},
\nonumber\\
U_{BC}^{(1/2)}\ket{0,2}_{BC}
&=\frac{\ket{2,0}_{B'C'}-\sqrt2\ket{1,1}_{B'C'}
+\ket{0,2}_{B'C'}}{2}.
\label{eq:app_two_photon_BS}
\end{align}
Both inputs contribute to the same bunched output components.
When one photon is detected and the other is lost from that same
output mode, their amplitudes remain indistinguishable.
The split \(\ket{1,1}_{B'C'}\) component from the \((0,2)\) input
adds population but has no counterpart from the \((1,1)\) input.
The uncorrected coherences have opposite signs for the two retained
records. The \(\pi\) phase shift of the vertical polarization for
the \((0,1)\) record reverses its sign, so the coherences add.
For the source phases used in Section~\ref{sec:resource_prep},
\begin{equation}
\begin{aligned}
{}_A\bra H\,{}_D\bra{\mathrm{cat}_{-}}\rho_{AD}
\ket V_A\ket{\mathrm{cat}_{+}}_D
&=\frac{\mathcal N^2e^{-|\alpha_{\mathrm{DV}}|^2}\eta(1-\eta)}{P_1}
\left(\frac{N_-}{N_+}\right)^2
\gamma\kappa(\alpha_{\mathrm{DV}}\kappa^2)^*
\\
&=\frac{\sqrt{P_{\mathrm{sep}}^{(H)}P_{\mathrm{sep}}^{(V)}/2}}{P_1}.
\end{aligned}
\label{eq:app_error_coherence}
\end{equation}
For general source phases, the magnitude is unchanged and the
phase is that of
\(\gamma\kappa(\alpha_{\mathrm{DV}}\kappa^2)^*\).
This gives the additional term in Eq.~\eqref{eq:rho_mixed_main}.

The terms with vacuum in \(A\) give
\begin{align}
P_{\mathrm{vac}}^{(-)}(\eta)
&=\mathcal N^2e^{-|\alpha_{\mathrm{DV}}|^2}\eta|\kappa|^2,
\nonumber\\
P_{\mathrm{vac}}^{(+)}(\eta)
&=\mathcal N^2e^{-|\alpha_{\mathrm{DV}}|^2}
\eta(1-\eta)|\kappa|^4\left(\frac{N_-}{N_+}\right)^4.
\label{eq:Pvac_herald}
\end{align}
The corresponding vacuum contribution to the unnormalized
conditional state is
\begin{equation}
\widetilde\rho_{\mathrm{vac}}
=\ket0\!\bra0_A\otimes\left[
P_{\mathrm{vac}}^{(-)}\ket{\mathrm{cat}_{-}}\!\bra{\mathrm{cat}_{-}}_D
+P_{\mathrm{vac}}^{(+)}\ket{\mathrm{cat}_{+}}\!\bra{\mathrm{cat}_{+}}_D
\right],
\qquad \Tr\widetilde\rho_{\mathrm{vac}}=P_{\mathrm{vac}}.
\label{eq:vacuum_block_herald}
\end{equation}
The single and double tap contributions have different numbers of
lost photons and therefore add incoherently in this vacuum block.

The five herald-compatible components with two photons in \(A\)
give
\begin{equation}
\begin{aligned}
P_{2A}(\eta)
=\mathcal N^2e^{-|\alpha_{\mathrm{DV}}|^2}\Bigg\{&
\eta\left(|\alpha_{\mathrm{DV}}\gamma|^2
+\frac{|\alpha_{\mathrm{DV}}|^4|\kappa|^2}{2}\right)
\\
&+p_{2\to1}(\eta)\left[
|\alpha_{\mathrm{DV}}\gamma\kappa|^2
+\frac{|\alpha_{\mathrm{DV}}|^4|\kappa|^4}{4}
\left(\frac{N_-}{N_+}\right)^4
+|\gamma|^4\right]\Bigg\}.
\end{aligned}
\label{eq:P2A_herald}
\end{equation}
These events contribute to the ancillary herald count before
measurement in \(A\), but are excluded from \(\rho_{AD}\).
The traces of the vacuum, one photon, and two photon contributions
sum to
\begin{equation}
P_{\mathrm{herald}}(\eta)
=P_{\mathrm{vac}}^{(-)}(\eta)+P_{\mathrm{vac}}^{(+)}(\eta)
+P_1(\eta)+P_{2A}(\eta)
\label{eq:app_total_herald}
\end{equation}
within the retained expansion. This decomposition of the probability
does not assume that the complete conditional state is incoherent
between different photon numbers in \(A\).

The common factor \(\mathcal N^2e^{-|\alpha_{\mathrm{DV}}|^2}\)
fixes the absolute probabilities and cancels from the normalized
one photon state and its conditional CV fidelities.
The vacuum contribution also vanishes under every one photon
polarization projection in Eq.~\eqref{eq:rhoD_cond}.
It therefore changes the probability of obtaining a usable event,
without changing that event's normalized conditional state.
At the parameters of Table~\ref{tab:prep_params_fixed} and
\(\eta=0.85\), extending the coherent seed to all photon numbers
while keeping \(n_B+n_C\leq2\) changes the total heralding
probability by approximately \(0.004\%\).
The one photon conditional state is unaffected by this extension.

\section{False-positive events in polarization BSM}
\label{app:pol_bsm_falsepos}

In this Appendix, we derive the false-positive contributions included
in the DV$\!\to$CV teleportation model. We first write the source terms
retained in the reduced model and identify the two-photon components
in mode \(A\) that are compatible with the resource heralding criterion.
At finite detector efficiency, these components can produce retained
\(\Phi^\pm\) records and contribute to the output with probabilities
\(P_{\mathrm{fp}}^{(+)}(a,b)\) and
\(P_{\mathrm{fp}}^{(-)}(a,b)\).

We write the total input to the teleportation stage as
\begin{equation}
\ket{\Omega}_{\mathit{in}ABCD}
=
\ket{\chi}_{\mathit{in}}\otimes\ket{\Xi}_{ABCD},
\qquad
\ket{\chi}_{\mathit{in}}
=
a\ket{H}_{\mathit{in}}+b\ket{V}_{\mathit{in}},
\qquad
|a|^2+|b|^2=1.
\label{eq:Omega_inABCD_fp_exact}
\end{equation}
We use the same truncation \(n_A\le2\) and \(n_B+n_C\le2\) as in the source order analysis, but we do not project mode \(A\) onto its logical single photon subspace, because the false-positive contributions of the polarization Bell measurement originate precisely from the two-photon components of \(A\) that remain present under this truncation.
The source amplitudes are those of Appendix~\ref{app:source_orders}.
Writing \(\ket{HH}_A\equiv\ket{2_H}_A\) and
\(\ket{VV}_A\equiv\ket{2_V}_A\), their relative expansions are
\begin{align}
\ket\Psi_{AB}\propto{}&
\ket{0_A,0_B}+\gamma\ket{H_A,1_B}
+\alpha_{\mathrm{DV}}\ket{V_A,0_B}
+\alpha_{\mathrm{DV}}\gamma\ket{HV_A,1_B}
+\gamma^2\ket{HH_A,2_B}
+\frac{\alpha_{\mathrm{DV}}^2}{\sqrt2}\ket{VV_A,0_B},
\nonumber\\[0.5ex]
\ket\Phi_{CD}\propto{}&
\ket0_C\ket{\mathrm{cat}_{+}}_D
+\kappa\ket1_C\ket{\mathrm{cat}_{-}}_D
+\frac{\kappa^2}{\sqrt2}\left(\frac{N_-}{N_+}\right)^2
\ket2_C\ket{\mathrm{cat}_{+}}_D.
\label{eq:CV_fp_exact}
\end{align}
The common prefactor of their product is
\(\mathcal N e^{-|\alpha_{\mathrm{DV}}|^2/2}\), with
\(\mathcal N\) defined in Eq.~\eqref{eq:source_normalization}.
The retained four-mode state is
\begin{align}
\ket\Xi_{ABCD}\simeq{}&
\mathcal N e^{-|\alpha_{\mathrm{DV}}|^2/2}\Bigg[
\ket{0_A,0_B,0_C}\ket{\mathrm{cat}_{+}}_D
+\kappa\ket{0_A,0_B,1_C}\ket{\mathrm{cat}_{-}}_D
\nonumber\\
&+\frac{\kappa^2}{\sqrt2}\left(\frac{N_-}{N_+}\right)^2
\ket{0_A,0_B,2_C}\ket{\mathrm{cat}_{+}}_D
\nonumber\\
&+\gamma\ket{H_A,1_B,0_C}\ket{\mathrm{cat}_{+}}_D
+\gamma\kappa\ket{H_A,1_B,1_C}\ket{\mathrm{cat}_{-}}_D
\nonumber\\
&+\alpha_{\mathrm{DV}}\ket{V_A,0_B,0_C}\ket{\mathrm{cat}_{+}}_D
+\alpha_{\mathrm{DV}}\kappa\ket{V_A,0_B,1_C}\ket{\mathrm{cat}_{-}}_D
\nonumber\\
&+\frac{\alpha_{\mathrm{DV}}\kappa^2}{\sqrt2}
\left(\frac{N_-}{N_+}\right)^2
\ket{V_A,0_B,2_C}\ket{\mathrm{cat}_{+}}_D
+\gamma^2\ket{2_H{}_A,2_B,0_C}\ket{\mathrm{cat}_{+}}_D
\nonumber\\
&+\alpha_{\mathrm{DV}}\gamma\ket{HV_A,1_B,0_C}\ket{\mathrm{cat}_{+}}_D
+\alpha_{\mathrm{DV}}\gamma\kappa\ket{HV_A,1_B,1_C}\ket{\mathrm{cat}_{-}}_D
\nonumber\\
&+\frac{\alpha_{\mathrm{DV}}^2}{\sqrt2}\ket{2_V{}_A,0_B,0_C}\ket{\mathrm{cat}_{+}}_D
+\frac{\alpha_{\mathrm{DV}}^2\kappa}{\sqrt2}
\ket{2_V{}_A,0_B,1_C}\ket{\mathrm{cat}_{-}}_D
\nonumber\\
&+\frac{\alpha_{\mathrm{DV}}^2\kappa^2}{2}
\left(\frac{N_-}{N_+}\right)^2
\ket{2_V{}_A,0_B,2_C}\ket{\mathrm{cat}_{+}}_D
\Bigg].
\label{eq:Xi_fp_exact}\end{align}

The five components with two photons in \(A\) that can produce
an ancillary herald are
\begin{align}
\mathcal N e^{-|\alpha_{\mathrm{DV}}|^2/2}\Bigg[&
\alpha_{\mathrm{DV}}\gamma\ket{HV_A,1_B,0_C}\ket{\mathrm{cat}_{+}}_D
+\alpha_{\mathrm{DV}}\gamma\kappa\ket{HV_A,1_B,1_C}\ket{\mathrm{cat}_{-}}_D
\nonumber\\
&+\frac{\alpha_{\mathrm{DV}}^2\kappa}{\sqrt2}
\ket{VV_A,0_B,1_C}\ket{\mathrm{cat}_{-}}_D
+\frac{\alpha_{\mathrm{DV}}^2\kappa^2}{2}\left(\frac{N_-}{N_+}\right)^2
\ket{VV_A,0_B,2_C}\ket{\mathrm{cat}_{+}}_D
\nonumber\\
&+\gamma^2\ket{HH_A,2_B,0_C}\ket{\mathrm{cat}_{+}}_D\Bigg].
\label{eq:Xi_fp_terms_exact}
\end{align}
The omitted term with \(VV\) in \(A\) and vacuum in both
\(B\) and \(C\) cannot produce an ancillary herald in the
absence of dark counts. The five joint incident populations are
\begin{align}
P_{\mathit{in}}(1,0;HV)
&=\mathcal N^2e^{-|\alpha_{\mathrm{DV}}|^2}|\alpha_{\mathrm{DV}}\gamma|^2,
\nonumber\\
P_{\mathit{in}}(1,1;HV)
&=\mathcal N^2e^{-|\alpha_{\mathrm{DV}}|^2}|\alpha_{\mathrm{DV}}\gamma\kappa|^2,
\nonumber\\
P_{\mathit{in}}(0,1;VV)
&=\frac{\mathcal N^2e^{-|\alpha_{\mathrm{DV}}|^2}}{2}|\alpha_{\mathrm{DV}}|^4|\kappa|^2,
\nonumber\\
P_{\mathit{in}}(0,2;VV)
&=\frac{\mathcal N^2e^{-|\alpha_{\mathrm{DV}}|^2}}{4}
|\alpha_{\mathrm{DV}}|^4|\kappa|^4\left(\frac{N_-}{N_+}\right)^4,
\nonumber\\
P_{\mathit{in}}(2,0;HH)
&=\mathcal N^2e^{-|\alpha_{\mathrm{DV}}|^2}|\gamma|^4.
\label{eq:Pin_fp_exact}
\end{align}
The associated cat projectors are
\begin{equation}
\rho_-=\ket{\mathrm{cat}_{-}}\!\bra{\mathrm{cat}_{-}},
\qquad
\rho_+=\ket{\mathrm{cat}_{+}}\!\bra{\mathrm{cat}_{+}}.
\label{eq:pointer_fp_exact}
\end{equation}
A single ancillary photon is retained with probability \(\eta\),
while two ancillary photons give exactly one registered photon
with probability
\begin{equation}
p_{2\to1}(\eta)=2\eta(1-\eta).
\label{eq:p2to1_fp_exact}
\end{equation}

For equal efficiencies in the four polarization detection channels,
the detector loss can equivalently be placed before the lossless
PBS and diagonal polarization analyzers. The probabilities that
two photons in \(A\) leave one surviving photon are
\begin{equation}
R_{HV\to H}=R_{HV\to V}=\eta_A(1-\eta_A),
\qquad
R_{HH\to H}=R_{VV\to V}=2\eta_A(1-\eta_A).
\label{eq:RA_fp_exact}
\end{equation}
These are survival probabilities for mode \(A\). To obtain a
Bell coincidence when one photon is lost from \(A\), the input
photon must also survive, supplying a further factor \(\eta_A\).
The first seven diagonal contributions are therefore
\begin{align}
\mathcal P_1:&\quad H_{\mathit{in}},HV_A,(1,0)\ \to\rho_+,
&P(\mathcal P_1)&=|a|^2P_{\mathit{in}}(1,0;HV)\eta\,\eta_A R_{HV\to H},
\nonumber\\
\mathcal P_2:&\quad V_{\mathit{in}},HV_A,(1,0)\ \to\rho_+,
&P(\mathcal P_2)&=|b|^2P_{\mathit{in}}(1,0;HV)\eta\,\eta_A R_{HV\to V},
\nonumber\\
\mathcal P_3:&\quad H_{\mathit{in}},HV_A,(1,1)\ \to\rho_-,
&P(\mathcal P_3)&=|a|^2P_{\mathit{in}}(1,1;HV)p_{2\to1}(\eta)\eta_A R_{HV\to H},
\nonumber\\
\mathcal P_4:&\quad V_{\mathit{in}},HV_A,(1,1)\ \to\rho_-,
&P(\mathcal P_4)&=|b|^2P_{\mathit{in}}(1,1;HV)p_{2\to1}(\eta)\eta_A R_{HV\to V},
\nonumber\\
\mathcal P_5:&\quad V_{\mathit{in}},VV_A,(0,1)\ \to\rho_-,
&P(\mathcal P_5)&=|b|^2P_{\mathit{in}}(0,1;VV)\eta\,\eta_A R_{VV\to V},
\nonumber\\
\mathcal P_6:&\quad V_{\mathit{in}},VV_A,(0,2)\ \to\rho_+,
&P(\mathcal P_6)&=|b|^2P_{\mathit{in}}(0,2;VV)p_{2\to1}(\eta)\eta_A R_{VV\to V},
\nonumber\\
\mathcal P_7:&\quad H_{\mathit{in}},HH_A,(2,0)\ \to\rho_+,
&P(\mathcal P_7)&=|a|^2P_{\mathit{in}}(2,0;HH)p_{2\to1}(\eta)\eta_A R_{HH\to H}.
\end{align}
Here each pair denotes \((n_B,n_C)\); the polarization labels
specify the incident input and the two photons in \(A\).

Two additional contributions occur when the input photon is lost.
An \(HV\) pair in \(A\) is routed to separate PBS output ports,
so detection of both photons gives one of the four retained records.
An \(HH\) or \(VV\) pair exits through one port and is rejected.
The additional probabilities are independent of the input polarization:
\begin{align}
P(\mathcal P_8)&=\eta_A^2(1-\eta_A)\eta\,
P_{\mathit{in}}(1,0;HV), \qquad \mathcal P_8\to\rho_+,
\nonumber\\
P(\mathcal P_9)&=\eta_A^2(1-\eta_A)p_{2\to1}(\eta)
P_{\mathit{in}}(1,1;HV), \qquad \mathcal P_9\to\rho_-.
\label{eq:fp_input_photon_lost}
\end{align}
For example, an \(H\) input and an \(HV\) pair in \(A\)
place two photons in one PBS output and one in the other.
The total probability of detecting exactly one photon per output
is \(2\eta_A^2(1-\eta_A)\), including loss of either photon
in the doubly occupied output.

The total odd and even cat false-positive probabilities are
\begin{align}
P_{\mathrm{fp}}^{(-)}(a,b)
&=P(\mathcal P_3)+P(\mathcal P_4)+P(\mathcal P_5)+P(\mathcal P_9),
\label{eq:Pminus_fp_exact}\\
P_{\mathrm{fp}}^{(+)}(a,b)
&=P(\mathcal P_1)+P(\mathcal P_2)+P(\mathcal P_6)+P(\mathcal P_7)+P(\mathcal P_8).
\label{eq:Pplus_fp_exact}
\end{align}

Coherence must also be retained when neither the detection record
nor the state in the lost modes distinguishes the contributing
amplitudes. The resource coherence
in Eq.~\eqref{eq:app_error_coherence} gives an off-diagonal output
coefficient proportional to \(a^*b\).
Among the two photon components in \(A\), the terms
\(HV\otimes\mathrm{cat}_{+}\) and
\(VV\otimes\mathrm{cat}_{-}\) from a single ancillary photon
retain coherence after loss of a \(V\) photon in \(A\).
The terms with two ancillary photons similarly retain coherence
between \(HH\otimes\mathrm{cat}_{+}\) and
\(HV\otimes\mathrm{cat}_{-}\), and between
\(HV\otimes\mathrm{cat}_{-}\) and
\(VV\otimes\mathrm{cat}_{+}\).
The bosonic factors follow from
\(\hat a_V\ket{VV}=\sqrt2\ket V\) and
\(\hat a_H\ket{HH}=\sqrt2\ket H\).
Combining both ancillary records and all four polarization records
with their phase corrections gives, for the real positive source
amplitudes used here,
\begin{equation}
\begin{aligned}
\Gamma(a,b)=\eta_A^2\Bigg[&
\sqrt{\frac{P_{\mathrm{sep}}^{(H)}P_{\mathrm{sep}}^{(V)}}{2}}\,a^*b
\\
&+(1-\eta_A)\Big\{
\Big[\eta\sqrt{2P_{\mathit{in}}(1,0;HV)P_{\mathit{in}}(0,1;VV)}
\\
&\hspace{6em}+p_{2\to1}(\eta)
\sqrt{P_{\mathit{in}}(1,1;HV)P_{\mathit{in}}(2,0;HH)}\Big]ab^*
\\
&\hspace{4em}+p_{2\to1}(\eta)
\sqrt{P_{\mathit{in}}(1,1;HV)P_{\mathit{in}}(0,2;VV)}\,a^*b
\Big\}\Bigg].
\end{aligned}
\label{eq:DVtoCV_extra_coherence}
\end{equation}
The square roots in this expression represent products of coherent
source amplitudes with their specified phases. They cannot be
inferred from populations alone if the relative phases are randomized.

The intended resource contributes the target projector with
probability \(\eta_A^2P_{\mathrm{succ}}^{(R)}(\eta)/2\),
while the diagonal resource contributions have selection factors
\(|b|^2\) and \(|a|^2\). The resulting output and retained
probability are

\begin{gather}
\begin{aligned}
\rho_{\mathrm{out}}=\frac{1}{P_{\Pi}(a,b)}\Bigg[&
\frac{\eta_A^2P_{\mathrm{succ}}^{(R)}(\eta)}{2}
\ket{\psi_{\mathrm{tel}}}\!\bra{\psi_{\mathrm{tel}}}
\\
&+\left(\eta_A^2|b|^2P_{\mathrm{sep}}^{(V)}
+P_{\mathrm{fp}}^{(+)}(a,b)\right)\rho_+
+\left(\eta_A^2|a|^2P_{\mathrm{sep}}^{(H)}
+P_{\mathrm{fp}}^{(-)}(a,b)\right)\rho_-
\\
&+\Gamma(a,b)\ket{\mathrm{cat}_{+}}\!\bra{\mathrm{cat}_{-}}
+\Gamma^*(a,b)\ket{\mathrm{cat}_{-}}\!\bra{\mathrm{cat}_{+}}
\Bigg],
\end{aligned}
\label{eq:rho_out_fp_exact}
\\[0.5ex]
P_{\Pi}(a,b)
=\eta_A^2\left[\frac{P_{\mathrm{succ}}^{(R)}(\eta)}{2}
+|b|^2P_{\mathrm{sep}}^{(V)}+|a|^2P_{\mathrm{sep}}^{(H)}\right]
+P_{\mathrm{fp}}^{(+)}(a,b)+P_{\mathrm{fp}}^{(-)}(a,b).
\label{eq:Pphi_fp_exact}
\end{gather}

These expressions agree with Eqs.~\eqref{eq:rho_out_mix_real}
and~\eqref{eq:P_Phi_norm}. The common source factor
\(\mathcal N^2e^{-|\alpha_{\mathrm{DV}}|^2}\) cancels from
the normalized output but is retained in absolute probabilities.
Vacuum in \(A\) produces no accepted polarization record with
the single photon input and no dark counts.

\section{CV$\boldsymbol{\to}$DV teleportation: details}
\label{app:CV-DV-details}

This appendix derives the CV$\!\to$DV teleportation protocol from the coherent-state expansion of the full joint state \(\ket{\Omega}_{\mathit{in},AD}\), using the coefficients defined in the main text. Parity projection gives the conditional DV output for each measurement outcome, and the squared norms of the projected states give the corresponding probabilities. The pure resource derivation below describes the ideal one photon contribution; the finite efficiency results use the conditional resource of Eq.~\eqref{eq:rho_mixed_main}.

\subsection{Coherent-state representation of input and resource states}
\label{app:CV-DV-state}

The unknown CV input is
\begin{align}
\ket{\psi_{\mathit{in}}}_{\mathit{in}}
&=
a\,\ket{\mathrm{cat}_{+}}_{\mathit{in}}
+b\,\ket{\mathrm{cat}_{-}}_{\mathit{in}}
\nonumber\\
&=
aN_{+}\bigl(\ket{+\alpha}_{\mathit{in}}+\ket{-\alpha}_{\mathit{in}}\bigr)
+
bN_{-}\bigl(\ket{+\alpha}_{\mathit{in}}-\ket{-\alpha}_{\mathit{in}}\bigr)
\label{eq:S3_psiin_4terms}
\end{align}

The ideal one photon resource, with \(|c_H|^2+|c_V|^2=1\), is
\begin{align}
\ket{R}_{AD}
&=
c_H\,\ket{H}_A\ket{\mathrm{cat}_{+}}_D
+c_V\,\ket{V}_A\ket{\mathrm{cat}_{-}}_D
\nonumber\\
&=
c_HN_{+}\ket{H}_A\bigl(\ket{+\alpha}_D+\ket{-\alpha}_D\bigr)
+
c_VN_{-}\ket{V}_A\bigl(\ket{+\alpha}_D-\ket{-\alpha}_D\bigr)
\label{eq:S3_resource_4terms}
\end{align}

Hence,
\begin{equation}
\ket{\Omega}_{\mathit{in},AD}
=
\ket{\psi_{\mathit{in}}}_{\mathit{in}}\otimes\ket{R}_{AD}
\label{eq:S3_Omega_def16}
\end{equation}
can be expanded:
\begin{align}
\ket{\Omega}_{\mathit{in},AD}
={}&
\ket{+\alpha}_{\mathit{in}}\ket{+\alpha}_{D}
\Big[
\left(a c_H N_{+}^{2} + b c_H N_{+}N_{-}\right)\ket{H}_{A}
+
\left(a c_V N_{+}N_{-} + b c_V N_{-}^{2}\right)\ket{V}_{A}
\Big]\nonumber\\
&+
\ket{+\alpha}_{\mathit{in}}\ket{-\alpha}_{D}
\Big[
\left(a c_H N_{+}^{2} + b c_H N_{+}N_{-}\right)\ket{H}_{A}
-
\left(a c_V N_{+}N_{-} + b c_V N_{-}^{2}\right)\ket{V}_{A}
\Big]\nonumber\\
&+
\ket{-\alpha}_{\mathit{in}}\ket{+\alpha}_{D}
\Big[
\left(a c_H N_{+}^{2} - b c_H N_{+}N_{-}\right)\ket{H}_{A}
+
\left(a c_V N_{+}N_{-} - b c_V N_{-}^{2}\right)\ket{V}_{A}
\Big]\nonumber\\
&+
\ket{-\alpha}_{\mathit{in}}\ket{-\alpha}_{D}
\Big[
\left(a c_H N_{+}^{2} - b c_H N_{+}N_{-}\right)\ket{H}_{A}
-
\left(a c_V N_{+}N_{-} - b c_V N_{-}^{2}\right)\ket{V}_{A}
\Big].
\label{eq:S3_16_16}
\end{align}

\subsection{Beam-splitter transformation in CV BSM}
\label{app:CV-DV-BS}

A balanced beam splitter acting on \((\mathit{in},D)\) gives
\begin{equation}
U_{\mathrm{BS}}^{(\mathit{in}{:}D)}
\ket{\beta}_{\mathit{in}}\ket{\gamma}_{D}
=
\ket{\frac{\beta+\gamma}{\sqrt2}}_{\mathit{in}'}
\ket{\frac{\beta-\gamma}{\sqrt2}}_{D'}.
\label{eq:S3_BS_rule16}
\end{equation}
Using \(\alpha_{\mathit{in}}=\alpha_D\equiv\alpha\),
\begin{align}
\ket{+\alpha}_{\mathit{in}}\ket{+\alpha}_{D}
&\rightarrow
\ket{+\sqrt2\,\alpha}_{\mathit{in}'}\ket{0}_{D'},
\nonumber \\
\ket{+\alpha}_{\mathit{in}}\ket{-\alpha}_{D}
&\rightarrow
\ket{0}_{\mathit{in}'}\ket{+\sqrt2\,\alpha}_{D'},
\nonumber \\
\ket{-\alpha}_{\mathit{in}}\ket{+\alpha}_{D}
&\rightarrow
\ket{0}_{\mathit{in}'}\ket{-\sqrt2\,\alpha}_{D'},
\nonumber \\
\ket{-\alpha}_{\mathit{in}}\ket{-\alpha}_{D}
&\rightarrow
\ket{-\sqrt2\,\alpha}_{\mathit{in}'}\ket{0}_{D'}.
\label{eq:S3_BS}
\end{align}

Applying this to each of the terms above,
\begin{align}
U_{\mathrm{BS}}^{(\mathit{in}{:}D)}\ket{\Omega}_{\mathit{in},AD}
={}&
\ket{+\sqrt{2}\alpha}_{\mathit{in}'}\ket{0}_{D'}
\Big[
\left(a c_H N_{+}^{2} + b c_H N_{+}N_{-}\right)\ket{H}_{A}
+
\left(a c_V N_{+}N_{-} + b c_V N_{-}^{2}\right)\ket{V}_{A}
\Big]\nonumber\\
&+
\ket{0}_{\mathit{in}'}\ket{+\sqrt{2}\alpha}_{D'}
\Big[
\left(a c_H N_{+}^{2} + b c_H N_{+}N_{-}\right)\ket{H}_{A}
-
\left(a c_V N_{+}N_{-} + b c_V N_{-}^{2}\right)\ket{V}_{A}
\Big]\nonumber\\
&+
\ket{0}_{\mathit{in}'}\ket{-\sqrt{2}\alpha}_{D'}
\Big[
\left(a c_H N_{+}^{2} - b c_H N_{+}N_{-}\right)\ket{H}_{A}
+
\left(a c_V N_{+}N_{-} - b c_V N_{-}^{2}\right)\ket{V}_{A}
\Big]\nonumber\\
&+
\ket{-\sqrt{2}\alpha}_{\mathit{in}'}\ket{0}_{D'}
\Big[
\left(a c_H N_{+}^{2} - b c_H N_{+}N_{-}\right)\ket{H}_{A}
-
\left(a c_V N_{+}N_{-} - b c_V N_{-}^{2}\right)\ket{V}_{A}
\Big].
\label{eq:S3_16_after_BS}
\end{align}

\subsection{Output states by BSM outcome}
\label{app:CV-DV-output}

The conditional DV states follow directly from the full state after the BS
in Eq.~\eqref{eq:S3_16_after_BS}.

The parity BSM on \((\mathit{in}',D')\) uses the projectors
\begin{equation}
\Pi_{\mathrm{vac}}=\ket{0}\bra{0},\qquad
\Pi_{\mathrm{e}}=\sum_{n=1}^{\infty}\ket{2n}\bra{2n},\qquad
\Pi_{\mathrm{o}}=\sum_{n=0}^{\infty}\ket{2n+1}\bra{2n+1},
\label{eq:S4_proj_direct}
\end{equation}
where \(\Pi_{\mathrm{e}}\) excludes the vacuum component. The only elementary
relations needed below are
\begin{align}
&\Pi_{\mathrm{e}}\ket{0}=0,
& &\Pi_{\mathrm{o}}\ket{0}=0,
\nonumber \\
&\Pi_{\mathrm{e}}\bigl(\ket{\beta}-\ket{-\beta}\bigr)=0,
& &\Pi_{\mathrm{o}}\bigl(\ket{\beta}+\ket{-\beta}\bigr)=0,
\label{eq:S4_direct}
\end{align}
with \(\beta=\sqrt2\,\alpha\). Thus, odd parity projects onto the antisymmetric coherent superposition, while even parity projects onto the symmetric nonvacuum contribution. The state in Eq.~\eqref{eq:S3_16_after_BS} has no component with photons in both output modes. Only the following five measurement records are therefore possible:
\[
(\mathrm{o},\mathrm{vac}),\quad
(\mathrm{vac},\mathrm{o}),\quad
(\mathrm{e},\mathrm{vac}),\quad
(\mathrm{vac},\mathrm{e}),\quad
(\mathrm{vac},\mathrm{vac})
\]

\paragraph*{\(\boldsymbol{(\mathrm{o},\mathrm{vac})}\).}
Here, \(\mathit{in}'\) is the bright port and \(D'\) is the vacuum. From
Eq.~\eqref{eq:S3_16_after_BS}, the terms that contribute to this branch are
\begin{align}
&
\ket{+\sqrt{2}\alpha}_{\mathit{in}'}\ket{0}_{D'}
\Big[
\left(a c_H N_{+}^{2} + b c_H N_{+}N_{-}\right)\ket{H}_{A}
+
\left(a c_V N_{+}N_{-} + b c_V N_{-}^{2}\right)\ket{V}_{A}
\Big]\nonumber\\
&+
\ket{-\sqrt{2}\alpha}_{\mathit{in}'}\ket{0}_{D'}
\Big[
\left(a c_H N_{+}^{2} - b c_H N_{+}N_{-}\right)\ket{H}_{A}
-
\left(a c_V N_{+}N_{-} - b c_V N_{-}^{2}\right)\ket{V}_{A}
\Big].
\label{eq:S4_ov_terms}
\end{align}
The odd parity projector on \(\mathit{in}'\) selects only the antisymmetric component
\(\ket{+\sqrt2\alpha}_{\mathit{in}'}-\ket{-\sqrt2\alpha}_{\mathit{in}'}\).
Accordingly, all terms proportional to the symmetric sum are removed, and the resulting unnormalized DV ket is
\begin{equation}
\ket{\psi^{\mathrm{unc}}_{\mathrm{o},\mathrm{vac}}}
\propto
b c_H N_{+}N_{-}\ket{H}_{A}
+
a c_V N_{+}N_{-}\ket{V}_{A}.
\label{eq:S4_ov_final}
\end{equation}

\paragraph*{\(\boldsymbol{(\mathrm{vac},\mathrm{o})}\).}
Here \(D'\) is the bright port and \(\mathit{in}'\) is the vacuum. From
Eq.~\eqref{eq:S3_16_after_BS}, the contributing terms are
\begin{align}
&
\ket{0}_{\mathit{in}'}\ket{+\sqrt{2}\alpha}_{D'}
\Big[
\left(a c_H N_{+}^{2} + b c_H N_{+}N_{-}\right)\ket{H}_{A}
-
\left(a c_V N_{+}N_{-} + b c_V N_{-}^{2}\right)\ket{V}_{A}
\Big]\nonumber\\
&+
\ket{0}_{\mathit{in}'}\ket{-\sqrt{2}\alpha}_{D'}
\Big[
\left(a c_H N_{+}^{2} - b c_H N_{+}N_{-}\right)\ket{H}_{A}
+
\left(a c_V N_{+}N_{-} - b c_V N_{-}^{2}\right)\ket{V}_{A}
\Big].
\label{eq:S4_vo_terms}
\end{align}
The odd parity in \(D'\) again keeps only the antisymmetric combination
\(\ket{+\sqrt2\alpha}_{D'}-\ket{-\sqrt2\alpha}_{D'}\), giving
\begin{equation}
\ket{\psi^{\mathrm{unc}}_{\mathrm{vac},\mathrm{o}}}
\propto
b c_H N_{+}N_{-}\ket{H}_{A}
-
a c_V N_{+}N_{-}\ket{V}_{A}.
\label{eq:S4_vo_final}
\end{equation}

\paragraph*{\(\boldsymbol{(\mathrm{e},\mathrm{vac})}\).}
This branch uses the same bright-\(\mathit{in}'\) terms as in
Eq.~\eqref{eq:S4_ov_terms}, but now even parity on \(\mathit{in}'\) keeps only
the nonvacuum part of the symmetric combination
\(\ket{+\sqrt2\alpha}_{\mathit{in}'}+\ket{-\sqrt2\alpha}_{\mathit{in}'}\). Hence, the
antisymmetric terms cancel, and the surviving DV ket becomes
\begin{equation}
\ket{\psi^{\mathrm{unc}}_{\mathrm{e},\mathrm{vac}}}
\propto
a c_H N_{+}^{2}\ket{H}_{A}
+
b c_V N_{-}^{2}\ket{V}_{A}.
\label{eq:S4_ev_final}
\end{equation}

\paragraph*{\(\boldsymbol{(\mathrm{vac},\mathrm{e})}\).}
This branch uses the same bright-\(D'\) terms as in Eq.~\eqref{eq:S4_vo_terms},
but now even parity on \(D'\) keeps only the nonvacuum part of the symmetric combination
\(\ket{+\sqrt2\alpha}_{D'}+\ket{-\sqrt2\alpha}_{D'}\). Therefore,
\begin{equation}
\ket{\psi^{\mathrm{unc}}_{\mathrm{vac},\mathrm{e}}}
\propto
a c_H N_{+}^{2}\ket{H}_{A}
-
b c_V N_{-}^{2}\ket{V}_{A}.
\label{eq:S4_ve_final}
\end{equation}

\paragraph*{\(\boldsymbol{(\mathrm{vac},\mathrm{vac})}\).}
For this branch, both output modes are projected onto vacuum. Because \(\Pi_{\mathrm{vac}}\) selects only the vacuum component, the odd coherent combination does not contribute. The surviving contribution originates from the even-cat components of both the input and the resource. The corresponding DV ket is
\begin{equation}
\ket{\psi^{\mathrm{unc}}_{\mathrm{vac},\mathrm{vac}}}
\propto
a c_H N_{+}^{2}\ket{H}_{A}.
\label{eq:S4_vv_final}
\end{equation}
This is the branch that has been discarded in the ideal CV\(\to\)DV teleportation protocol.

The feedforward operations on the output state are
\begin{equation}
U_{\mathrm{o},\mathrm{vac}}=X_A,\qquad
U_{\mathrm{vac},\mathrm{o}}=Z_AX_A,\qquad
U_{\mathrm{vac},\mathrm{e}}=Z_A,\qquad
U_{\mathrm{e},\mathrm{vac}}=I_A.
\label{eq:S4_ff_direct}
\end{equation}
For a balanced resource with \(c_H=c_V\), the odd outcomes recover the target at any nonzero encoding amplitude. The even outcomes approach the same target as the amplitude increases and the normalization coefficients become approximately equal, $ N_{+} \approx N_{-} $. In this limit, all four retained outcomes give the same target qubit,
\begin{equation}
a\,c_H\,\ket{H}_{A}+b\,c_V\,\ket{V}_{A},
\label{eq:S4_target_direct}
\end{equation}
which reduces, after normalization, to \(a\ket{H}_A+b\ket{V}_A\).

\subsection{Success probability}
\label{app:CV-DV-prob}

The probability of each BSM outcome follows from the full state after the BS, \(U_{\mathrm{BS}}^{(\mathit{in}{:}D)}\ket{\Omega}_{\mathit{in},AD}\),
using the conditional states obtained above. Each probability depends on the input amplitudes
\(a,b\), the resource coefficients \(c_H,c_V\), and the norms of the projected CV states.

Let
\begin{equation}
\beta=\sqrt2\,\alpha,
\qquad
r=|\beta|^{2}=2|\alpha|^{2}.
\label{eq:S5_beta_r}
\end{equation}
For a coherent state \(\ket{\beta}\), the single-port overlap probabilities are
\begin{equation}
\bra{\beta}\Pi_{\mathrm{vac}}\ket{\beta}
=e^{-r}, \quad
\bra{\beta}\Pi_{\mathrm{o}}\ket{\beta}
=e^{-r}\sinh r, \quad
\bra{\beta}\Pi_{\mathrm{e}}\ket{\beta}
=e^{-r}(\cosh r-1).
\label{eq:S5_K}
\end{equation}
The absence of components with photons in both outputs restricts the measurement to the five records
\[
(\mathrm{o},\mathrm{vac}),\quad
(\mathrm{vac},\mathrm{o}),\quad
(\mathrm{e},\mathrm{vac}),\quad
(\mathrm{vac},\mathrm{e}),\quad
(\mathrm{vac},\mathrm{vac})
\]
listed above.

The unnormalized DV output states are
\begin{align}
\ket{\psi^{\mathrm{unc}}_{\mathrm{o},\mathrm{vac}}}
&=
2N_{+}N_{-}\sqrt{\bra{\beta}\Pi_{\mathrm{o}}\ket{\beta}}\,
\bigl(c_H b\,\ket{H}_{A}+c_V a\,\ket{V}_{A}\bigr),
\nonumber
\\
\ket{\psi^{\mathrm{unc}}_{\mathrm{vac},\mathrm{o}}}
&=
2N_{+}N_{-}\sqrt{\bra{\beta}\Pi_{\mathrm{o}}\ket{\beta}}\,
\bigl(c_H b\,\ket{H}_{A}-c_V a\,\ket{V}_{A}\bigr),
\nonumber
\\
\ket{\psi^{\mathrm{unc}}_{\mathrm{e},\mathrm{vac}}}
&=
\sqrt{\bra{\beta}\Pi_{\mathrm{e}}\ket{\beta}}\,
\bigl(2c_HN_{+}^{2}a\,\ket{H}_{A}+2c_VN_{-}^{2}b\,\ket{V}_{A}\bigr),
\nonumber
\\
\ket{\psi^{\mathrm{unc}}_{\mathrm{vac},\mathrm{e}}}
&=
\sqrt{\bra{\beta}\Pi_{\mathrm{e}}\ket{\beta}}\,
\bigl(2c_HN_{+}^{2}a\,\ket{H}_{A}-2c_VN_{-}^{2}b\,\ket{V}_{A}\bigr),
\nonumber
\\
\ket{\psi^{\mathrm{unc}}_{\mathrm{vac},\mathrm{vac}}}
&=
4N_{+}^{2}e^{-r/2}\,c_H a\,\ket{H}_{A}.
\label{eq:S5_branch}
\end{align}
The corresponding probabilities are the squared norms of these states, written as
\begin{align}
P_{\mathrm{o},\mathrm{vac}}
=
P_{\mathrm{vac},\mathrm{o}}
&=
4N_{+}^{2}N_{-}^{2}\,\bra{\beta}\Pi_{\mathrm{o}}\ket{\beta}\,
\bigl(|c_H|^{2}|b|^{2}+|c_V|^{2}|a|^{2}\bigr),
\nonumber
\\
P_{\mathrm{e},\mathrm{vac}}
=
P_{\mathrm{vac},\mathrm{e}}
&=
4\,\bra{\beta}\Pi_{\mathrm{e}}\ket{\beta}\,
\bigl(|c_H|^{2}N_{+}^{4}|a|^{2}+|c_V|^{2}N_{-}^{4}|b|^{2}\bigr),
\nonumber
\\
P_{\mathrm{vac},\mathrm{vac}}
&=
16N_{+}^{4}e^{-r}\,|c_H|^{2}|a|^{2}.
\label{eq:S5_Pvv_step}
\end{align}

Substituting Eqs.~\eqref{eq:S5_K} and the cat-state
normalizations
\begin{equation}
N_{+}^{2}=\frac{1}{2(1+e^{-2|\alpha|^{2}})},
\quad
N_{-}^{2}=\frac{1}{2(1-e^{-2|\alpha|^{2}})},
\label{eq:S5_Npm}
\end{equation}
one finds
\begin{equation}
4N_{+}^{2}N_{-}^{2}\,\bra{\beta}\Pi_{\mathrm{o}}\ket{\beta}=\frac12,
\quad
4N_{-}^{4}\,\bra{\beta}\Pi_{\mathrm{e}}\ket{\beta}=\frac12,
\quad
4N_{+}^{4}\,\bra{\beta}\Pi_{\mathrm{e}}\ket{\beta}
=
\frac12\left(
\frac{1-e^{-2|\alpha|^{2}}}{1+e^{-2|\alpha|^{2}}}
\right)^{2}.
\label{eq:S5_identity}
\end{equation}
Using these relations, the probabilities reduce to
\begin{align}
P_{\mathrm{o},\mathrm{vac}}
=
P_{\mathrm{vac},\mathrm{o}}
&=
\frac12\bigl(|c_H|^{2}|b|^{2}+|c_V|^{2}|a|^{2}\bigr),
\nonumber
\\
P_{\mathrm{e},\mathrm{vac}}
=
P_{\mathrm{vac},\mathrm{e}}
&=
\frac12\,|c_H|^{2}|a|^{2}
\left(
\frac{1-e^{-2|\alpha|^{2}}}{1+e^{-2|\alpha|^{2}}}
\right)^{2}
+
\frac12\,|c_V|^{2}|b|^{2},
\nonumber
\\
P_{\mathrm{vac},\mathrm{vac}}
&=
\frac{4e^{-2|\alpha|^{2}}}{\bigl(1+e^{-2|\alpha|^{2}}\bigr)^{2}}
\,|c_H|^{2}|a|^{2}.
\label{eq:S5_Pvv}
\end{align}
The total success probability is
\begin{equation}
P_{\mathrm{succ}}
=1-P_{\mathrm{vac},\mathrm{vac}}
=
1-
\frac{4e^{-2|\alpha|^{2}}}{\bigl(1+e^{-2|\alpha|^{2}}\bigr)^{2}}
\,|c_H|^{2}|a|^{2}.
\label{eq:S5_Psucc_final}
\end{equation}

For the balanced resource used in the main text, \(|c_H|=|c_V|=1/\sqrt2\), this becomes
\begin{equation}
P_{\mathrm{succ}}
=
1-
\frac{2e^{-2|\alpha|^{2}}}{\bigl(1+e^{-2|\alpha|^{2}}\bigr)^{2}}\,|a|^{2}.
\label{eq:S5_Psucc_balanced}
\end{equation}
Thus, the only contribution discarded is the double-vacuum outcome, which arises
from the even-cat components of both the input and the resource.
The odd cat state \(\ket{\mathrm{cat}_{-}}\) contains no vacuum component.
This is why the CV input associated with target \(\ket H\) can have a finite discard probability
even in the ideal protocol: it is a parity selection effect, not a loss effect.

\subsection{Results by BSM outcome}
\label{app:CV-DV-results}

Tables~\ref{tab:appendix_ideal_outcomes} and~\ref{tab:appendix_loss_outcomes} resolve the CV$\to$DV teleportation by individual parity records. The averaged results quoted in Sec.~\ref{sec:CVtoDV} are obtained from these entries after discarding the $(\mathrm{vac},\mathrm{vac})$ record and combining the four retained outcomes with their corresponding probabilities. In this way, the tables make explicit how the success probability is set by the retained nonvacuum parity records, while the conditional overlap depends on the specific measurement outcome.

In the ideal case, the symmetry of the balanced Bell measurement is reflected in the equal probabilities for $(\mathrm{vac},\mathrm{e})$ and $(\mathrm{e},\mathrm{vac})$, and likewise for $(\mathrm{vac},\mathrm{o})$ and $(\mathrm{o},\mathrm{vac})$. The basis targets $\ket{H}$ and $\ket{V}$ are recovered with unit overlap for every retained outcome, but their probability distributions are different: $\ket{V}$ has no discarded $(\mathrm{vac},\mathrm{vac})$ contribution, while $\ket{H}$ retains a finite vacuum branch. For the balanced superpositions $\ket{D}$, $\ket{A}$, $\ket{R}$, and $\ket{L}$, the odd parity records still give unit overlap, while the even nonvacuum records give a slightly smaller overlap. These branch specific values explain the averaged ideal fidelities reported in the main text.

For finite efficiency, Eq.~\eqref{eq:rho_after_loss_main} is evaluated with the full one photon resource of Eq.~\eqref{eq:rho_mixed_main}, including the coherence derived in Appendix~\ref{app:source_orders}. The Kraus map in Eq.~\eqref{eq:pure_loss_kraus} acts on each coherent state matrix element as
\[
\mathcal T_\eta\!\left(\ket\beta\!\bra{\beta'}\right)
=\exp\!\left[-(1-\eta)\left(
\frac{|\beta|^2+|\beta'|^2}{2}-\beta'^*\beta\right)\right]
\ket{\sqrt\eta\,\beta}\!\bra{\sqrt\eta\,\beta'}.
\]
Applying this map before the parity projectors retains both the source coherence and its modification by CV loss. Pure loss cannot populate a vacuum mode, so the same five CV records exhaust the outcome probabilities under the assumed amplitude and mode matching.

With equal finite efficiencies, the symmetry between the two output ports is still preserved, but loss increases the discarded vacuum contribution and separates the retained records into parity dependent classes. For $\ket{H}$, the odd records remain more faithful than the even records, whereas for $\ket{V}$ the ordering is reversed. Linear superpositions $\ket{D}$ and $\ket{A}$ remain comparatively robust in both parity classes, while $\ket{R}$ and $\ket{L}$ show a larger reduction because their transfer depends more sensitively on the relative phase coherence between the logical components. The probabilities and overlaps for the individual records therefore account for the averaged finite efficiency results discussed in Sec.~\ref{sec:CVtoDV}.

Both tables are conditioned on exactly one photon in \(A\). The finite efficiency table uses the source parameters of Table~\ref{tab:prep_params_fixed} and the truncation \(n_A\leq2\), \(n_B+n_C\leq2\) of Appendix~\ref{app:source_orders}, followed by ideal one photon selection in \(A\). Multiplying a listed \(P_{ij}\) by \(\eta_h\) gives the joint probability of that CV record and a one photon output per ancillary herald; multiplying by \(P_1\) gives the corresponding probability per preparation attempt. These are not the probabilities of CV records without output postselection. In particular, a retained CV record can accompany vacuum or two photons in \(A\). With an inefficient PNRD in \(A\), a two-photon input can give one detected photon with probability \(2\eta_A(1-\eta_A)\); such events would require an additional output detection model and are not included in the figures or tables here.

\begin{table*}[t]
\centering
\caption{%
Outcome-resolved CV$\to$DV teleportation using the ideal balanced resource $\ket R$, unit detector efficiency, and $\alpha=0.8$.
The CV inputs are labeled by their target polarization states. Probabilities are conditioned on the one photon resource, and fidelities are conditional overlaps after the Pauli correction, in percent. The outcome order is $(\mathit{in}',D')$.
Dashes denote discarded $(\mathrm{vac},\mathrm{vac})$ outcomes.}
\label{tab:appendix_ideal_outcomes}
\vspace{0.5ex}
\begin{tabular}{llcc}
\hline\hline
Input label & Outcome $(\mathit{in}',D')$ & $P(\text{outcome})$ & $F_{ij}$ (\%) \\
\hline
$\ket{H}$ &
$\mathrm{vac},\mathrm{vac}$ & 0.3404 & --- \\
& $\mathrm{vac},\mathrm{e}$ & 0.0798 & 100.00 \\
& $\mathrm{vac},\mathrm{o}$ & 0.2500 & 100.00 \\
& $\mathrm{e},\mathrm{vac}$ & 0.0798 & 100.00 \\
& $\mathrm{o},\mathrm{vac}$ & 0.2500 & 100.00 \\
\hline
$\ket{V}$ &
$\mathrm{vac},\mathrm{vac}$ & 0.0000 & --- \\
& $\mathrm{vac},\mathrm{e}$ & 0.2500 & 100.00 \\
& $\mathrm{vac},\mathrm{o}$ & 0.2500 & 100.00 \\
& $\mathrm{e},\mathrm{vac}$ & 0.2500 & 100.00 \\
& $\mathrm{o},\mathrm{vac}$ & 0.2500 & 100.00 \\
\hline
$\ket{D},\ket{A},\ket{R},\ket{L}$ &
$\mathrm{vac},\mathrm{vac}$ & 0.1702 & --- \\
& $\mathrm{vac},\mathrm{e}$ & 0.1649 & 92.82 \\
& $\mathrm{vac},\mathrm{o}$ & 0.2500 & 100.00 \\
& $\mathrm{e},\mathrm{vac}$ & 0.1649 & 92.82 \\
& $\mathrm{o},\mathrm{vac}$ & 0.2500 & 100.00 \\
\hline\hline
\end{tabular}
\end{table*}

\begin{table*}[t]
\centering
\caption{%
Outcome-resolved CV$\to$DV teleportation with detector efficiencies
$\eta_{B'}=\eta_{C'}=\eta_{D'}=\eta_{\mathit{in}'}=0.85$.
The resource is the normalized one photon state of Eq.~\eqref{eq:rho_mixed_main}, with the source parameters of Table~\ref{tab:prep_params_fixed}, $\alpha=0.8$, and the probabilities in Table~\ref{tab:rates_total}.
The CV inputs are labeled by their target polarization states. Probabilities and fidelities are conditioned on the ancillary herald and ideal one photon postselection in $A$; fidelities are conditional overlaps after the Pauli correction, in percent. The outcome order is $(\mathit{in}',D')$.
Dashes denote discarded $(\mathrm{vac},\mathrm{vac})$ results.}
\label{tab:appendix_loss_outcomes}
\vspace{0.5ex}
\begin{tabular}{llcc}
\hline\hline
Input label & Outcome $(\mathit{in}',D')$ & $P(\text{outcome})$ & $F_{ij}$ (\%) \\
\hline
$\ket{H}$ &
$\mathrm{vac},\mathrm{vac}$ & 0.4020 & --- \\
& $\mathrm{vac},\mathrm{e}$ & 0.0756 & 74.68 \\
& $\mathrm{vac},\mathrm{o}$ & 0.2234 & 90.15 \\
& $\mathrm{e},\mathrm{vac}$ & 0.0756 & 74.68 \\
& $\mathrm{o},\mathrm{vac}$ & 0.2234 & 90.15 \\
\hline
$\ket{V}$ &
$\mathrm{vac},\mathrm{vac}$ & 0.0681 & --- \\
& $\mathrm{vac},\mathrm{e}$ & 0.1962 & 90.15 \\
& $\mathrm{vac},\mathrm{o}$ & 0.2698 & 74.68 \\
& $\mathrm{e},\mathrm{vac}$ & 0.1962 & 90.15 \\
& $\mathrm{o},\mathrm{vac}$ & 0.2698 & 74.68 \\
\hline
$\ket{D},\ket{A}$ &
$\mathrm{vac},\mathrm{vac}$ & 0.2350 & --- \\
& $\mathrm{vac},\mathrm{e}$ & 0.1359 & 93.80 \\
& $\mathrm{vac},\mathrm{o}$ & 0.2466 & 98.66 \\
& $\mathrm{e},\mathrm{vac}$ & 0.1359 & 93.80 \\
& $\mathrm{o},\mathrm{vac}$ & 0.2466 & 98.66 \\
\hline
$\ket{R},\ket{L}$ &
$\mathrm{vac},\mathrm{vac}$ & 0.2350 & --- \\
& $\mathrm{vac},\mathrm{e}$ & 0.1359 & 79.72 \\
& $\mathrm{vac},\mathrm{o}$ & 0.2466 & 83.01 \\
& $\mathrm{e},\mathrm{vac}$ & 0.1359 & 79.72 \\
& $\mathrm{o},\mathrm{vac}$ & 0.2466 & 83.01 \\
\hline\hline
\end{tabular}
\end{table*}

\clearpage

\bibliography{References}

\end{document}